\documentclass{aa}
\usepackage{graphicx}
\usepackage{txfonts}
\usepackage{epsfig}
\usepackage{natbib}
\usepackage{graphicx}
\usepackage{multirow}
\usepackage{lscape}
\usepackage{mathrsfs,amssymb}
\usepackage{amsmath}
\usepackage{lineno}
\usepackage{placeins}
\usepackage{lipsum}
\usepackage{subcaption}         
\usepackage{lscape}                                     
\usepackage{placeins}          
\usepackage{xcolor}
\usepackage{adjustbox}
\newcommand       \Angstrom     {\,{\rm \AA}}

\newcommand       \cm           {\,{\rm cm}}

\newcommand       \eV           {\,{\rm eV}}

\newcommand       \K            {\,{\rm K}}

\newcommand       \gtsim        {\gtrsim}

\newcommand       \mum          {\,{\rm \mu m}}
\newcommand       \nm          {\,{\rm nm}}

\newcommand       \simali       {\sim\,}

\newcommand	  \NC          {N_{\rm C}}
\newcommand	  \NH          {N_{\rm H}}

\begin{document}
\title{On the electronic absorption spectra
of specific aromatic molecules in space}
\titlerunning{Electronic absorption spectra of aromatic molecules}
\author{
Qi~Lin\inst{1,2}
\and
X.J.~Yang\inst{1,2}
\and
Aigen Li\inst{2} 
          }
\authorrunning{Q.~Lin, X.J.~Yang \& A.~Li}
\institute{Hunan Key Laboratory for Stellar and Interstellar Physics 
and School of Physics and Optoelectronics,
Xiangtan University, Hunan 411105, China\\
\email{xjyang@xtu.edu.cn}
\and
Department of Physics and Astronomy,
             University of Missouri,
             Columbia, MO 65211, USA \\
\email{lia@missouri.edu}
}
\date{Received XX XX, XXXX; accepted XX XX, XXXX}
\abstract
{
Like radio rotational transitions,
ultraviolet (UV) and visible 
electronic transitions
of molecules are sensitive to
their skeletal characteristics,
and hence the electronic absorption spectra
offer a promising probe of individual aromatic
molecules in the interstellar medium (ISM).
}
{To facilitate UV space telescopes
to search for specific aromatic molecules
in the ISM, we compute the electronic absorption
spectra of ten cyano-substituted aromatic molecules
as well as benzene and indene.
These molecules have already been detected
in the ISM through their radio rotational spectra,
except benzene for which the detection
was based on its $\nu_4$ bending band
at $\simali$14.85$\mum$.
}
{We perform quantum chemical calculations,
by using density functional theory
with the B3LYP hybrid functional
and the 6-31+G(d) basis set.
We benchmark this method against
CAM-B3LYP, $\omega$B97X-D,
and EOM-CCSD calculations
for a representative subset of
four molecules and their cations.
}
{
We derive the wavelengths
and oscillator strengths of
the electronic transitions
of all these molecules
and their cations as well as
their parent chromophores
for cyano-substituted species.
The benchmark shows that B3LYP/6-31+G(d)
reproduces the strongest UV bands of neutral
species with a mean absolute error of
$\simali$0.06$\eV$, while the weak visible
and near infrared transitions of cations
show a systematic blue-shift
of $\simali$0.15--0.20$\eV$.
}
{By providing their accurate wavelengths
and oscillator strengths of electronic transitions,
this study offers spectroscopic guidance
for UV/visible observations to search for specific
PAH molecules in space, and allows
a quantitative connection
of the computed transitions
(e.g., oscillator strengths)
to observable quantities
(e.g., optical depths and molecular column densities).
}
\maketitle
\nolinenumbers
\section{Introduction\label{sec:intro}}
The identification of specific polycyclic aromatic
hydrocarbon (PAH) molecules in the interstellar
medium (ISM) has long been a central challenge
in astrochemistry.
Since the 1980s, the so-called
"unidentified infrared (IR)" emission (UIE)
bands at 3.3, 6.2, 7.7, 8.6, and 11.2$\mum$
have been widely attributed to PAHs
\citep{Leger1984A&A...137L...5L,
Allamandola1985ApJ...290L..25A}.
Despite decades of observational, laboratory,
and theoretical efforts,
not a single PAH species has yet been
convincingly identified through its vibrational
spectra in the IR.\footnote{
  In recent years, a dozen small specific PAH
  molecules have been identified in the ISM.
  But these identifications were made through their
  rotational spectra in the radio
  (see McCarthy \& McGuire 2026),
  not through their vibrational spectra in the IR.
}
The UIE bands are attributed to collective emission
from many different PAH species and thus do not
allow one to fingerprint individual PAH molecules.
The unambiguous identification of specific PAH
molecules in the ISM requires specific spectroscopic
information that probes their unique molecular structures.

One effective way to detect specific PAH molecules
in space is based on their radio rotational spectra.
Indeed, as mentioned earlier, a handful of specific
PAH molecules have been identified in the ISM
through their pure rotational transitions
at radio frequencies. 
These detections,
mainly made toward the cold dark cloud TMC-1,
are predominantly cyano-substituted species,
including 1- and 2-cyanonaphthalene
\citep{McGuire_2021Sci...371.1265M},
1- and 5-cyanoacenaphthylene
\citep{Cernicharo_2024A&A...690L..13C},
1-, 2-, and 4-cyanopyrene
\citep{Wenzel_2024Sci...386..810W, Wenzel2025NatAs...9..262W},
and cyanocoronene
\citep{Wenzel2025ApJ...984L..36W}.
These molecules are not pure PAH species;
instead, they are derivatives of PAHs,
with a hydrogen atom substituted by
a CN group. 
This substitution produces
a permanent electric dipole moment,
which makes these molecules visible
at radio wavelengths.
In addition to these CN-substituted species,
indene, a molecule composed of
a six-membered benzene ring fused
with a five-membered cyclopentene ring,
has also been identified in the ISM, also
through its radio rotational spectrum
\citep{Burkhardt2021ApJ...913L..18B,
Cernicharo2021A&A...649L..15C}.
Indene is the first pure PAH molecule
ever detected in the ISM.
With an asymmetrical structure,
indene is a polar molecule and has
a permanent dipole moment
and this enables its detection through
rotational spectroscopy.
Subsequently, 2-cyanoindene (C$_9$H$_7$CN),
a nitrile derivative of indene, has also been
detected in TMC-1
\citep{Sita_2022ApJ...938L..12S}.
  
\begin{figure*}
\sidecaption
\includegraphics[width=12cm]{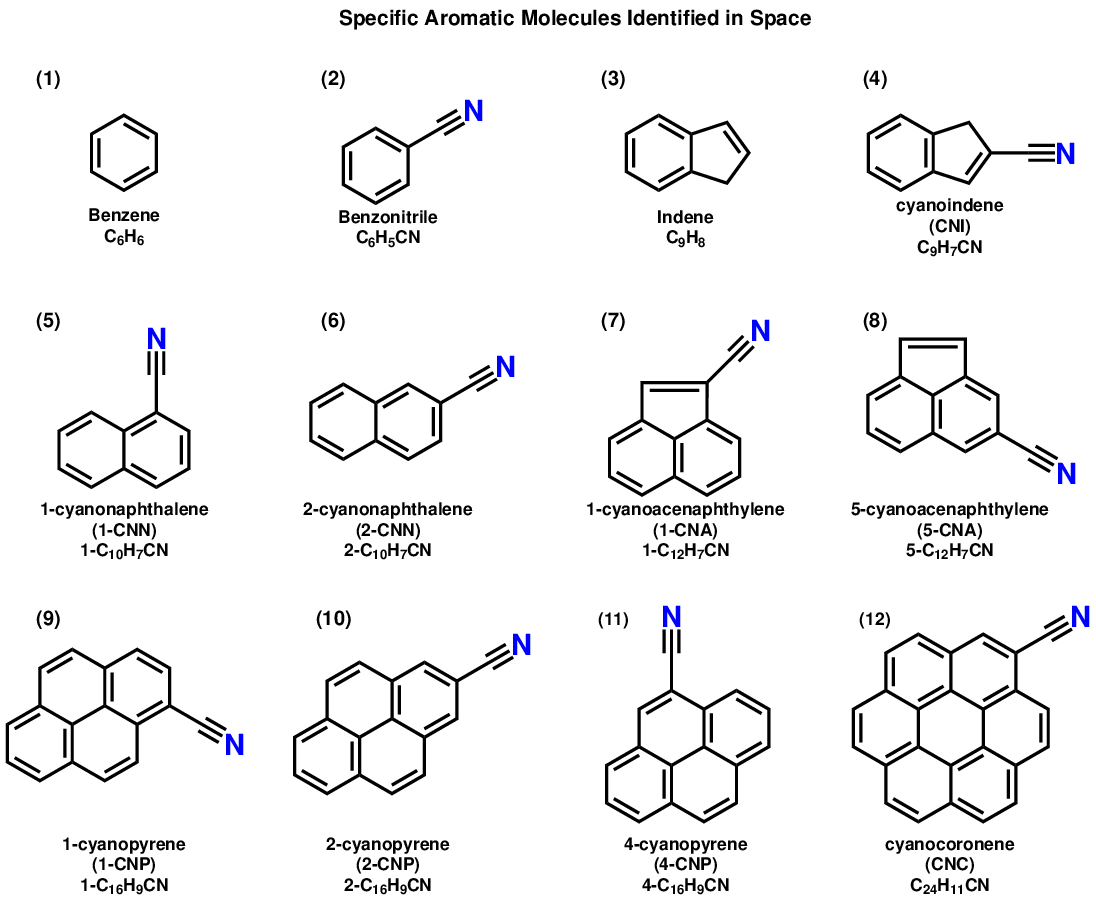}
\caption{\label{fig:12molecules}
Target molecules for TD-DFT computations
of their electronic absorption spectra.
Except benzene that was identified through
its $\nu_4$ bending band at $\simali$14.85$\mum$,
all these molecules have been detected in the ISM
through their radio rotational transitions.
}
\end{figure*}

Radio observations, however,
can only probe molecules
that possess a permanent dipole moment.
Many interstellar PAHs, especially compact
and highly symmetric ones,
have tiny or zero dipole moments
and are therefore invisible
to radio telescopes.
The UIE bands, which reveal the presence
of a large population of such molecules
\citep{Leger1984A&A...137L...5L,
Allamandola1985ApJ...290L..25A},
are thought to be predominantly carried by
compact, pericondensed PAHs with sizes of
several tens to several hundreds of carbon atoms
\citep{Tielens2008ARA&A..46..289T,
Li2020NatAs...4..339L}.
These molecules are structurally stable
and likely represent the dominant PAH
population in the ISM.
Moreover, the UIE bands provide information
about functional groups rather than specific
molecular structures.
The observed UIE bands are a convolution
of vibrational modes from a large number
of different PAH species, which makes it
difficult to identify individual molecules
from their IR spectra alone (see, e.g., Li 2020).

Unlike the vibrational UIE bands,
the electronic absorption spectra
in the ultraviolet (UV) and visible
wavelength range offer a promising
probe of individual molecules.
Also, unlike rotational transitions,
which depend on the presence of
a dipole moment, electronic transitions
are governed by the $\pi$-electron system
of the aromatic skeleton.
These transitions produce distinct absorption features
that are characteristic of the molecular structure.
Each PAH molecule has a unique electronic fingerprint
in the UV/visible region,
determined by its size, shape, and symmetry.
Therefore, the UV/visible spectra can serve as
molecular fingerprints for unambiguous identification
of specific PAH species.

In this work, we compute
the electronic absorption spectra
of twelve specific aromatic molecules
and their cations as well as their parent
chromophores, covering the UV/visible
wavelength range extending to the Lyman limit.
These molecules, including benzene, indene and
ten CN-substituted species, have already been
detected in the ISM,
mostly through their radio
rotational spectra.\footnote{%
  Benzene was detected through a single weak
  absorption feature arising from
  its $\nu_4$ bending mode
  at $\simali$14.85$\mum$
  (Cernicharo et al.\ 2001, Tabone et al.\ 2023).
  }
By providing accurate wavelengths and oscillator
strengths of electronic transitions,
our calculations offer spectroscopic guidance
for UV/visible observations to search for specific
PAH molecules in space.
This paper is organized as follows.
In Sect.~\ref{sec:methods}, we describe
the target molecules and computational methods.
The results are presented in Sect.~\ref{sec:results}
and discussed in Sect.~\ref{sec:discussion}.
Our major conclusions are summarized
in Sect.~\ref{sec:summary}.

\section{Target molecules and computational methods}
\label{sec:methods}
We perform quantum chemical computations on
the electronic transitions of twelve specific aromatic
molecules and their chromophores
in neutral and cationic states.
These molecules have already been identified
in space through their rotational spectra,
except benzene for which the detection was made
through its $\nu_4$ bending band
at $\simali$14.85$\mum$.
The chemical structures
of these target molecules
are shown in Fig.~\ref{fig:12molecules}.
We group these twelve molecules into
six groups according to
their parent chromophores,
as demonstrated in Figs.~2--7.
The parent molecules are
benzene ($\mathrm{C_6H_6}$),
indene ($\mathrm{C_9H_8}$),
naphthalene ($\mathrm{C_{10}H_8}$),
acenaphthylene ($\mathrm{C_{12}H_8}$),
pyrene ($\mathrm{C_{16}H_{10}}$),
and coronene ($\mathrm{C_{24}H_{12}}$).
Their corresponding cyano derivatives
are benzonitrile ($\mathrm{C_6H_5CN}$),
cyanoindene (CNI, $\mathrm{C_9H_7CN}$),
1-, 2-cyanonaphthalene (1-, 2-CNN, $\mathrm{C_{10}H_7CN}$),
1-, 5-cyanoacenaphthylene (1-, 5-CNA, $\mathrm{C_{12}H_7CN}$),
1-, 2-, 4-cyanopyrene (1-, 2-, 4-CNP, $\mathrm{C_{16}H_9CN}$),
and cyanocoronene ($\mathrm{C_{24}H_{11}CN}$).
This set covers
a wide range of molecular sizes,
from a single benzene ring
to seven fused rings.
It also contains both pure hydrocarbons
and cyano-substituted species,
as well as molecules with
only six-membered rings
and those containing both
six- and five-membered rings.
Such diversity allows us to investigate
how molecular structure and size
affect the electronic absorption spectra.
In addition, both neutral and cationic forms
are considered, as interstellar PAHs are known
to be ionized, and ionization can significantly
alter their electronic spectra.
By computing the absorption spectra
for both charge states,
we can assess how ionization
affects the wavelengths,
widths, and intensities
of the electronic transitions.
%

\begin{figure*}
\sidecaption
\includegraphics[width=12cm]{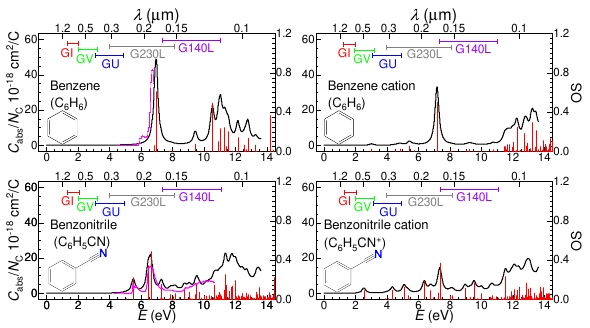}
\caption{Computed electronic absorption
cross  sections per carbon atom
as a function of photon energy ($E$),
$C_{\rm abs}(E)/N_{\rm C}$,
for neutral benzene (C$_{6}$H$_{6}$),
cationic benzene (C$_{6}$H$_{6}^{+}$),
neutral benzonitrile (C$_{6}$H$_{5}$CN),
and cationic benzonitrile (C$_{6}$H$_{5}$CN$^{+}$).
The spectra are obtained from TD-DFT calculations.
The red vertical lines mark the computed
vertical electronic transitions with their heights
measuring their oscillator strengths
(OS, $f$; see right axis).
The dominant $\pi^{*}\leftarrow\pi$ transitions
are identified and those with wavelengths
longer than 200\,nm and oscillator strengths
 greater than 0.001 are summarized
in Appendix Table~\ref{tab:benzene}.
Also shown are the experimental absorption
spectra (magenta lines) of benzene \citep{Robin1975}
and benzonitrile \citep{Rajasekhar2022JQSRT.28308159R}.
The horizontal bars show the wavelength coverages
of the GU, GV and GI bands of CSST as well as
the G140L and G230L bands of HST.
 }
\label{fig:spectra_benzene}
\end{figure*}

We perform quantum chemical calculations
with the Gaussian 16 software package \citep{Frisch2016}.
We use density functional theory (DFT)
with the B3LYP hybrid functional
and the 6-31+G(d) basis set
to optimize the ground-state geometries.
We choose this level of theory
because it balances accuracy
and computational cost
for medium-sized aromatic systems.
After each optimization,
we compute harmonic vibrational frequencies
to confirm that the optimized structures
are true minima on the potential energy surface.
All reported structures
have no imaginary frequencies.

We calculate electronic excitation energies
and oscillator strengths
with time-dependent DFT
\citep[TD-DFT;][]{Runge1984PhRvL..52..997R}
at the same B3LYP/6-31+G(d) level.
The TD-DFT implementation in Gaussian 16
works in the frequency domain
and solves for individual excited states
by diagonalizing the Casida equations.
This approach provides detailed information
for each transition,
including excitation energy,
oscillator strength,
and orbital contributions.
However, as the photon energy increases,
especially into the far-UV region,
the density of states rises rapidly.
Consequently, the number of excited states
required to cover a given energy range increases sharply,
and the computational cost grows steeply.

To span the wavelength range
up to the Lyman limit
and to account for spectral broadening,
we request approximately $10^3$ singlet
and triplet excited states
for each molecule.
We choose these numbers
so that the highest-energy states
lie several electron volts above 13.6$\eV$.
When we later convolve the discrete transitions
with Lorentzian profiles,
the tails of these higher-lying states
contribute to the absorption cross section
at 13.6$\eV$.
Therefore, the calculated cross section
at the Lyman edge does not
suffer from an artificial cut-off;
the convolution properly
includes all relevant contributions
from transitions beyond the formal limit.
We have verified that the convolutional
spectrum at 13.6$\eV$ is converged
with respect to the number of excited states:
increasing the number of states beyond
$\simali$10$^3$ would only change
the cross section at the Lyman edge
by less than a few percent.
The nature of these high-energy states
will be discussed in Sect.~\ref{sec:discussion}.

For each molecule,
we extract the vertical transition energies
and oscillator strengths from the TD-DFT output.
For the open-shell cations,
we perform unrestricted TD-DFT (UB3LYP)
with the same number of excited states,
but the subsequent procedures
are identical to those for the neutral
counterparts.
To generate a continuous absorption spectrum,
we convolve the discrete transitions
with Lorentzian profiles using an uniform
full width at half maximum (FWHM)
of $\gamma=0.3\eV$.
This broadening parameter
accounts for intrinsic lifetime and
unresolved vibrations,
which are typical for thin films 
of large molecules
\citep{Steglich2011ApJ...742....2S}.
The absorption cross section
per carbon atom, $C_{\rm abs}(E)/N_{\rm C}$,
is calculated from the sum of
the discrete transitions as
\begin{equation}\label{eq:Cabs}
\frac{C_{\rm abs}(E)}{N_{\rm C}}
= \frac{1}{N_{\rm C}}
  \sum_i \frac{2\pi^2 e^2 \hbar}{m_e c}
  f_i \,
\frac{1}{2\pi}
  \frac{\gamma}{(E - E_i)^2 + (\gamma/2)^2} ~~,
\end{equation}
where $e$ is the elementary charge,
$\hbar$ is the reduced Planck constant,
$m_e$ is the electron mass,
$c$ is the speed of light,
$f_i$ and $E_i$ are the oscillator strength
and excitation energy of the $i$-th transition,
respectively, and $\gamma$ is the FWHM
of the Lorentzian profile.
For each transition,
we adopt $\gamma = 0.3\eV$. 
As will be shown later,
such a width is consistent with
the experimental spectra (see Sect.~3).

\section{Results}
\label{sec:results}

We compute the electronic absorption spectra
of the target molecules and their cations
over the UV/visible range extending to the Lyman limit.
The spectra are presented in Figs.~2--7,
and the corresponding transition wavelengths
and oscillator strengths
for the dominant $\pi^*\leftarrow\pi$ transitions
are tabulated in
Appendix Tables~\ref{tab:benzene}--\ref{tab:coronene}.
\footnote{Appendix Tables~\ref{tab:benzene}--\ref{tab:coronene} 
list all vertical electronic transitions
with wavelengths longer than 200~nm
and oscillator strengths (OS, $f$) greater than 0.001.
}

We validate our computational approach
by comparing our computed spectra
with available experimental data.
With the Lorentzian broadening FWHM
of $\gamma=0.3\eV$, our computed spectra
for neutral benzene, indene, and 1-CNN
show good agreement
with the experimental spectra
in both peak positions and intensities
(see Figs.~2--4).
For the gas-phase spectra of
CNI cation,
naphthalene,
naphthalene cation,
pyrene,
pyrene cation,
and 1-CNP,
our calculations reproduce
the overall spectral envelopes,
although differences in band shapes
and peak positions are observed.
These discrepancies arise from two factors.
First, our calculations consider
only vertical transitions
and do not include vibrational relaxation
in the excited electronic states,
which prevents the reproduction of
vibronic fine structures
seen in gas-phase spectra.
Second, the peak positions of cationic species
show deviations from the experiments
(e.g., CNI cation in Fig.~3,
naphthalene cation in Fig.~4,
and pyrene cation in Fig.~6),
which will be discussed in Sect.~\ref{sec:discussion}.
%

\begin{figure*}
\sidecaption
\includegraphics[width=12cm]{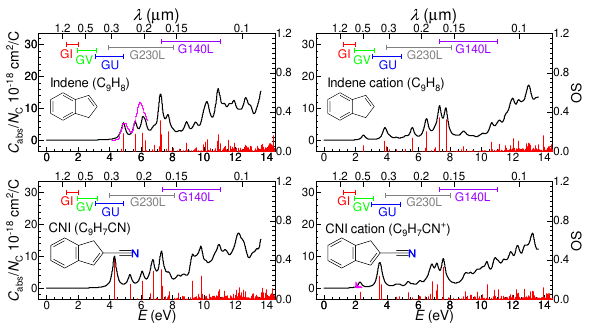}
\caption{Same as Fig.~2 but for neutral indene (C$_{9}$H$_{8}$),
cationic indene (C$_{9}$H$_{8}^{+}$),
neutral cyanoindene (CNI, C$_{9}$H$_{7}$CN),
and cationic cyanoindene (CNI$^{+}$, C$_{9}$H$_{7}$CN$^{+}$).
The computed spectra exhibit multiple $\pi^{*}\leftarrow\pi$ bands
with varying intensities and peak positions 
 (see Appendix Table~\ref{tab:indene}).
Also shown are the experimental absorption
spectra (magenta lines) of indene
\citep{Robin1975, Li2024MNRAS.529.4425L}
and CNI cation \citep{Douglas_Walker2025ESC.....9..134D}.
}
\label{fig:spectra_indene}
\end{figure*}

\begin{figure*}
\sidecaption
\includegraphics[width=12cm]{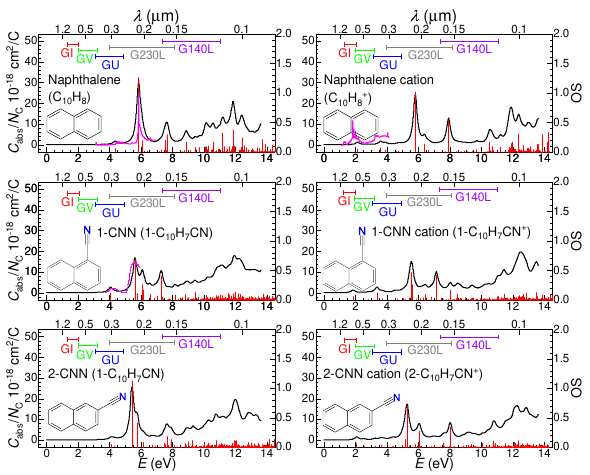}
\caption{Same as Fig.~2 but for neutral
and cationic forms of naphthalene (C$_{10}$H$_{8}$),
1-cyanonaphthalene (1-CNN, 1-C$_{10}$H$_{7}$CN),
and 2-cyanonaphthalene (2-CNN, 2-C$_{10}$H$_{7}$CN).
Also shown are the experimental absorption
spectra (magenta lines) of neutral and cationic naphthalene 
\citep{Halasinski2005ApJ...628..555H}
and neutral 1-CNN \citep{Li2024ApJ...961..107L}.
The assignments of the transitions
are presented in 
Appendix Table~\ref{tab:naphthalene_cnn}.
}
\label{fig:spectra_naphthalene}
\end{figure*}

\begin{table}
\centering
\caption{Summary of the strongest and most astrophysically 
relevant electronic transitions for the target molecules 
and their cations. 
}
\label{tab:summary}
\small
\setlength{\tabcolsep}{3pt}
\begin{tabular}{lcc}
\noalign{\smallskip} \hline \hline \noalign{\smallskip}
Species & UV band$^a$ & A-type band$^b$ \\
        & $\lambda$/nm ($f$) & $\lambda$/nm ($f$) \\
\noalign{\smallskip} \hline \noalign{\smallskip}
Benzene (C$_6$H$_6$)                    & 178.2 (0.611) & ---            \\
Benzene cation (C$_6$H$_6^+$)           & 179.4 (0.001) & 410.8 (0.021)  \\
Benzonitrile (C$_6$H$_5$CN)             & 192.0 (0.344) & ---            \\
Benzonitrile cation (C$_6$H$_5$CN$^+$)  & 194.7 (0.186) & 489.4 (0.090)  \\
Indene (C$_9$H$_8$)                     & 203.2 (0.189) & ---            \\
Indene cation (C$_9$H$_8^+$)            & 221.2 (0.137) & 493.9 (0.059)  \\
CNI (C$_9$H$_7$CN)                      & 204.3 (0.187) & ---            \\
CNI cation (C$_9$H$_7$CN$^+$)           & 204.7 (0.037) & 541.9 (0.076)  \\
Naphthalene (C$_{10}$H$_8$)             & 212.0 (1.260) & ---            \\
Naphthalene cation (C$_{10}$H$_8^+$)    & 213.7 (1.021) & 579.3 (0.053)  \\
1-CNN (1-C$_{10}$H$_7$CN)               & 221.1 (0.688) & ---            \\
1-CNN cation (1-C$_{10}$H$_7$CN$^+$)    & 224.3 (0.469) & 669.1 (0.058)  \\
2-CNN (2-C$_{10}$H$_7$CN)               & 228.6 (1.129) & ---            \\
2-CNN cation (2-C$_{10}$H$_7$CN$^+$)    & 234.4 (0.703) & 595.3 (0.070)  \\
Acenaphthylene (C$_{12}$H$_8$)          & 222.2 (0.454) & ---            \\
Acenaphthylene cation (C$_{12}$H$_8^+$) & 216.6 (0.382) & 1574.3 (0.005) \\
1-CNA (1-C$_{12}$H$_7$CN)               & 214.9 (0.322) & ---            \\
1-CNA cation (1-C$_{12}$H$_7$CN$^+$)    & 222.5 (0.157) & 1670.2 (0.003) \\
5-CNA (5-C$_{12}$H$_7$CN)               & 199.3 (0.431) & ---            \\
5-CNA cation (5-C$_{12}$H$_7$CN$^+$)    & 217.8 (0.227) & 1634.1 (0.006) \\
Pyrene (C$_{16}$H$_{10}$)               & 231.8 (0.799) & ---            \\
Pyrene cation (C$_{16}$H$_{10}^+$)      & 223.9 (0.551) & 410.9 (0.253)  \\
1-CNP (1-C$_{16}$H$_9$CN)               & 199.5 (0.585) & ---            \\
1-CNP cation (1-C$_{16}$H$_9$CN$^+$)    & 224.7 (0.295) & 429.7 (0.317)  \\
2-CNP (2-C$_{16}$H$_9$CN)               & 253.9 (0.620) & ---            \\
2-CNP cation (2-C$_{16}$H$_9$CN$^+$)    & 245.1 (0.595) & 413.8 (0.231)  \\
4-CNP (4-C$_{16}$H$_9$CN)               & 205.8 (0.653) & ---            \\
4-CNP cation (4-C$_{16}$H$_9$CN$^+$)    & 207.6 (0.503) & 432.4 (0.194)  \\
Coronene (C$_{24}$H$_{12}$)             & 302.8 (0.690) & ---            \\
Coronene cation (C$_{24}$H$_{12}^+$)    & 309.3 (0.587) & 669.6 (0.064)  \\
CNC (C$_{24}$H$_{11}$CN)                & 316.8 (0.522) & ---            \\
CNC cation (C$_{24}$H$_{11}$CN$^+$)     & 315.4 (0.389) & 699.4 (0.071)  \\
\noalign{\smallskip} \hline \noalign{\smallskip}
\end{tabular}
\tablefoot{
Complete transition lists are provided 
in Appendix Tables~A.1--A.6.\\
\tablefoottext{a}{Strongest $\pi^*\leftarrow\pi$ transition in the UV.}
\tablefoottext{b}{Most prominent SOMO-involved A-type transition in the visible/NIR, if present.}
}
\end{table}

All computed spectra exhibit
common systematic characteristics.
The most prominent of these are the
strong $\pi^*\leftarrow\pi$
transitions in the UV region,
with the most pronounced bands
typically located between 200 and 300~nm.
Weaker features appear in the visible
and, for cations, often extend into
the near IR (NIR).
These spectral characteristics are determined
by the molecular size, symmetry, and charge state,
and they provide unique electronic fingerprints
for each species.

\subsection{Overall spectral features}

For all parent PAHs and their cyano derivatives,
the absorption spectra are dominated by several
intense $\pi^*\leftarrow\pi$ transitions in the UV.
The wavelengths and oscillator strengths
of the strongest and most astrophysically
relevant transitions of each species
are summarized in Table~\ref{tab:summary}.
The strongest bands of the neutral molecules
generally have oscillator strengths $f \gtrsim 0.1$,
with the most intense transitions reaching
$f \approx 1.26$ for naphthalene
(7$\leftarrow$0 at 211.96\,nm)
and $f \approx 1.13$ for 2-cyanonaphthalene
(3$\leftarrow$0 at 228.56\,nm).
The peak positions of the strongest transitions
shift systematically to longer wavelengths
as the molecular size increases:
from $\sim 178$--181\,nm for benzene
to $\sim 303$\,nm for coronene,
and from $\sim 192$--224\,nm for benzonitrile
to $\sim 317$\,nm for cyanocoronene.
This redshift is a consequence
of the increasing extension
of the $\pi$-electron system 
in larger aromatic molecules.

The computed spectra of neutral molecules,
obtained from discrete vertical transitions
convolved with a Lorentzian profile of 0.3$\eV$ FWHM,
exhibit multiple distinct absorption bands in the UV region.
In contrast, the cationic spectra
are generally broader and smoother,
with fewer resolved features.
This broadening is attributed
to the increased density 
of electronic states in the cations,
which leads to a larger number
of closely spaced transitions
that merge into a continuous envelope after convolution.
The cation spectra also display
additional weak transitions
in the visible and NIR regions
(e.g., indene cation at 493.91\,nm with $f=0.059$;
naphthalene cation at 579.25\,nm with $f=0.053$),
which are absent in the neutral species.
These low-energy transitions arise
from excitations involving
the singly occupied molecular orbital
(SOMO) of the cation,
so-called A-type transitions.\footnote{
  In PAH cations, three types of electronic transitions
  are distinguished, based on the SOMO involvement
  (Steglich et al. 2011):
(1) A-type: doubly occupied $\rightarrow$ SOMO,
appearing in the visible/NIR;
(2) B-type: SOMO $\rightarrow$ virtual orbitals;
(3) C-type: doubly occupied $\rightarrow$ virtual orbitals
(conventional $\pi^*\leftarrow\pi$ transitions).
The intense UV bands of both neutral and cationic PAHs
are predominantly of C-type transitions,
while the weak visible/NIR features of cations
are of A-type transitions.
A correlation between the A-type band energy
and the first ionization potential has also been
established experimentally
\citep{Cataldo2010AcSpA..77..998C}.
In the context of the diffuse interstellar bands (DIBs),
the absorption band of compact PAH ions is of type A, 
correlating with strong and broad DIBs
\citep{Salama1996ApJ...458..621S}.
%
}
The presence of these A-type transitions
is a characteristic electronic signature
of open-shell PAH cations.

\subsection{Effects of cyano substitution}
Cyano substitution systematically alters
the electronic absorption spectra
of the parent PAHs.
The most notable effect is a redshift
of the strong $\pi^*\leftarrow\pi$ bands.
For example, the strongest transition of benzene
(8$\leftarrow$0 at 178.20\,nm, $f=0.611$)
shifts to 192.01\,nm (4$\leftarrow$0, $f=0.344$)
in benzonitrile.
Similarly, the most intense band of naphthalene
(7$\leftarrow$0 at 211.96\,nm, $f=1.260$)
moves to 228.56\,nm (3$\leftarrow$0, $f=1.129$)
in 2-CNN.
For coronene, the degenerate 4$\leftarrow$0
and 3$\leftarrow$0 transitions
at 302.81\,nm ($f=0.690$)
shift to $\simali$316--318\,nm in CNC
(4$\leftarrow$0 at 316.81\,nm, $f=0.522$;
3$\leftarrow$0 at 317.72\,nm, $f=0.394$).

In addition to the redshift,
cyano substitution often increases
the number of resolved transitions,
reflecting the reduced molecular symmetry.
The parent molecules with high symmetry
(e.g., benzene, coronene)
exhibit fewer but stronger bands,
whereas their cyano derivatives
show a richer spectral structure
with more numerous but generally weaker features.
For instance, coronene has only a few prominent bands
in the 200--310\,nm range,
while CNC displays a dense series of transitions
between 200 and 320\,nm 
(see Appendix Table~\ref{tab:coronene}).
The oscillator strengths of the strongest bands
are generally reduced upon cyano substitution,
but the total integrated absorption
over the UV range remains comparable.

Despite the differences, their spectra
are generally similar.
The spectral similarity
between each parent PAH and its cyano derivative
reflects the fact that the electronic transitions
are primarily governed by the aromatic chromophore,
i.e., the portion of the molecule
where the electrons
are delocalized in $\pi$ orbitals.
As shown in previous experimental 
and theoretical studies
on hydrogenated PAHs 
\citep{Halasinski2005ApJ...628..555H},
the addition of substituents
that do not fundamentally alter
the aromatic $\pi$-electron system
leaves the main features 
of the electronic spectrum
largely unchanged.
While the experimental spectra of
\cite{Halasinski2005ApJ...628..555H}
exhibit vibronic structure
due to vibrational resolution,
the underlying electronic transitions are determined
by the same $\pi^*\leftarrow\pi$ excitations
of the aromatic backbone.
Our computed vertical transitions,
broadened by $\gamma=0.3\eV$,
capture the essential electronic structure
without attempting to model vibronic details.
This chromophore concept is also supported
by recent experimental work on CNI cations
\citep{Douglas_Walker2025ESC.....9..134D},
which shows that the electronic spectrum is dominated
by the common $\pi^*\leftarrow\pi$ transitions
of the aromatic system,
with the cyano group introducing
only modest perturbations 
to the electronic energy levels.
Thus, the cyano derivatives retain
the essential electronic features
of their parent PAH spectra,
while the cyano group shifts the transitions
to longer wavelengths
and introduces additional bands.
%

\begin{figure*}
\sidecaption
\includegraphics[width=12cm]{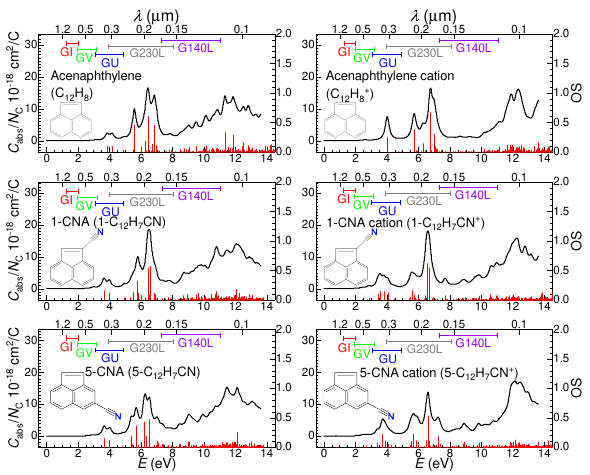}
\caption{Same as Fig.~2 but for neutral and
cationic acenaphthylene (C$_{12}$H$_{8}$),
1-cyanoacenaphthylene (1-CNA, 1-C$_{12}$H$_{7}$CN),
and 5-cyanoacenaphthylene (5-CNA, 5-C$_{12}$H$_{7}$CN).
The assignments of the transitions
are presented in Appendix Table~\ref{tab:acenaphthylene_cna}.
}
\label{fig:spectra_acenaphthylene}
\end{figure*}

\begin{figure*}
\sidecaption
\includegraphics[width=12cm]{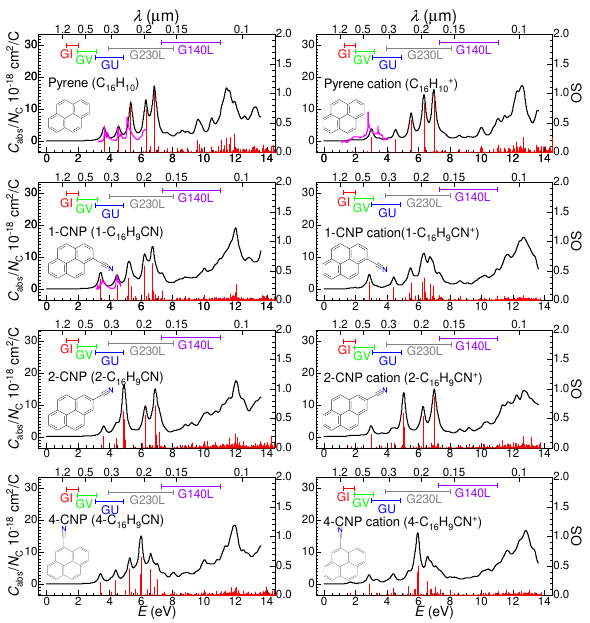}
\caption{Same as Fig.~2 but for neutral
and cationic pyrene (C$_{16}$H$_{10}$),
1-cyanopyrene (1-CNP, 1-C$_{16}$H$_{9}$CN),
2-cyanopyrene (2-CNP, 2-C$_{16}$H$_{9}$CN),
and 4-cyanopyrene (4-CNP, 4-C$_{16}$H$_{9}$CN).
Also shown are the experimental absorption
spectra (magenta lines) of neutral 
and cationic pyrene 
\citep{Halasinski2005ApJ...628..555H}
and neutral 1-CNP \citep{Robin1975}.
The assignments of the transitions
are presented in Appendix Table~\ref{tab:pyrene}.
}
\label{fig:spectra_pyrene}
\end{figure*}

\begin{figure*}
\sidecaption
\includegraphics[width=12cm]{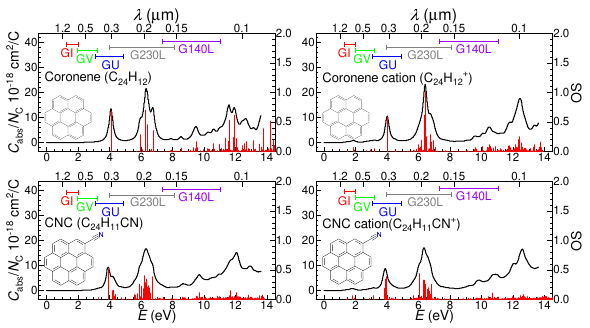}
\caption{Same as Fig.~2 but for neutral and
cationic coronene (C$_{24}$H$_{12}$)
and cyanocoronene (CNC, C$_{24}$H$_{11}$CN).
The assignments of the transitions
are presented in Appendix Table~\ref{tab:coronene}.
}
\label{fig:spectra_coronene}
\end{figure*}

\subsection{Effects of ionization}
Ionization of the parent PAHs
produces substantial changes
in the electronic spectra.
The most prominent effect is the broadening
and smoothing of the UV bands,
as mentioned above.
For benzene, the strong 178.20\,nm band
(8$\leftarrow$0, $f=0.611$)
is replaced by a weaker and broader feature in the cation
(14$\leftarrow$0 at 179.44\,nm, $f=0.001$),
while new bands appear at longer wavelengths
(e.g., 4$\leftarrow$0 at 410.76\,nm, $f=0.021$).
For naphthalene, the cation spectrum exhibits
a strong transition at 213.65\,nm
(18$\leftarrow$0, $f=1.021$)
that is blueshifted relative
to the neutral 211.96\,nm band,
but the overall profile
is significantly broadened.

Ionization also introduces new absorption bands
in the visible and NIR regions.
These low-energy transitions
are characteristic of open-shell cations
and arise from SOMO-involved A-type excitations
(\citealt{Halasinski2005ApJ...628..555H}).
For example, the indene cation shows
a band at 493.91\,nm ($f=0.059$),
the naphthalene cation has bands
at 416.32\,nm ($f=0.006$)
and 579.25\,nm ($f=0.053$),
and the pyrene cation displays
a series of visible bands
including 410.85\,nm
(5$\leftarrow$0, $f=0.253$)
and 456.02\,nm
(4$\leftarrow$0, $f=0.015$).
The coronene cation exhibits weak bands
extending to 847.78\,nm
(2$\leftarrow$0, $f=0.013$).
These visible/NIR features
are of particular interest
for astronomical searches,
as they fall in a wavelength range
accessible to ground-based
telescopes.

The broadening of
the UV bands upon ionization
can be understood in terms
of the increased density
of electronic states in the cation.
As shown in \cite{Halasinski2005ApJ...628..555H},
the removal of an electron
from the $\pi$-system of a PAH
introduces new electronic transitions (A-type)
and increases the overall density of excited states.
When these discrete transitions are convoluted
with our $\gamma=0.3\eV$ Lorentzian profile,
the increased state density results
in broader and smoother absorption envelopes
compared to the neutral species.
This is a purely electronic effect
and does not require
invoking vibrational coupling.

\subsection{Combined effects of
cyano substitution and ionization}
When both cyano substitution
and ionization are present,
the spectra exhibit a combination
of the effects described above.
The cyano-substituted cations generally show
broader and smoother UV bands
than their neutral counterparts,
with peak positions
that are further redshifted
relative to the parent cations.
For example, the benzonitrile cation has a strong band
at 194.67\,nm (20$\leftarrow$0, $f=0.186$)
that is redshifted relative to the benzene cation (179.44\,nm),
and it also displays visible bands
at 472.71\,nm (4$\leftarrow$0, $f=0.001$)
and 489.44\,nm (3$\leftarrow$0, $f=0.090$).
The 1-CNN cation shows
a dense series of transitions
between 197 and 370\,nm,
with the strongest band at 224.31\,nm
(21$\leftarrow$0, $f=0.469$),
and weak bands extending to 669.07\,nm
(2$\leftarrow$0, $f=0.058$).
The 2-CNN cation exhibits
an even richer spectrum,
with a strong band at 234.41\,nm
(18$\leftarrow$0, $f=0.703$)
and a very weak NIR transition
at 1224.71\,nm (1$\leftarrow$0, $f=0.005$).

For the larger molecules,
the cyano-substituted cations display
the most complex spectra among
all four charge/substitution states.
The 1-CNP cation has numerous transitions
between 199 and 430\,nm,
with the strongest at 224.68\,nm
(37$\leftarrow$0, $f=0.295$)
and 279.95\,nm (19$\leftarrow$0, $f=0.217$),
plus a strong visible band at 429.65\,nm
(5$\leftarrow$0, $f=0.317$).
The CNC cation shows
a particularly dense spectrum
in the 200--320\,nm range,
with multiple transitions
having oscillator strengths $f>0.1$,
and visible/NIR bands at 396.10\,nm
(10$\leftarrow$0, $f=0.065$),
479.91\,nm (6$\leftarrow$0, $f=0.018$),
and 699.35\,nm (4$\leftarrow$0, $f=0.071$).
These spectral features provide
a rich set of electronic fingerprints
superimposed on the interstellar
extinction curves
that can be used to search for
these specific PAH species.
Recent experimental measurements
of the electronic spectrum of CNI cation
\citep{Douglas_Walker2025ESC.....9..134D}
show that the $2 \leftarrow 0$ origin transition
occurs at 16,549$\cm^{-1}$ (6041.8\Angstrom~in vacuum).
While the experimental spectra in
\cite{Douglas_Walker2025ESC.....9..134D}
are vibrationally resolved
and display clear vibronic progressions,
our computed vertical transitions
with a $\gamma=0.3\eV$ broadening
provide the overall electronic envelope.
The agreement in the peak positions
of the dominant electronic transitions
confirms that the cyano substituent
does not fundamentally alter
the electronic structure of the chromophore,
but merely shifts the electronic energy levels.
Our computed spectra for CNI cations
(see Fig.~3 and Appendix Table~\ref{tab:indene})
are fully consistent with this experimental picture,
showing a rich series of $\pi^*\leftarrow\pi$ transitions
that are broader and redshifted
relative to the neutral species.

\section{Discussion and astrophysical implications}
\label{sec:discussion}
\subsection{Computational uncertainties}
To quantify the uncertainties of our
computational protocol, we utilized three
different methods---CAM-B3LYP,
EOM-CCSD/cc-pVDZ, and $\omega$B97X-D---and
performed additional calculations on a representative
subset of four molecules---benzene, naphthalene, pyrene,
and 2-cyanoindene (CNI)---including both neutral
and cationic forms, as described in Sect.~\ref{sec:methods}.
The computed results are presented in Appendix
Tables~\ref{tab:benchmark_detailed}--\ref{tab:benchmark_os}.

The experimental spectra used for comparison
were digitized from the literature
(\citealt{Robin1975};
\citealt{Halasinski2005ApJ...628..555H};
\citealt{Douglas_Walker2025ESC.....9..134D}).
Peak positions were identified as local maxima
in the smoothed spectra.
For oscillator strengths, we note that these references
only reported the absorbance in arbitrary units
without absolute calibration.
Therefore, our quantitative comparison of $f$-values
is restricted to the relative band intensities
normalized to the strongest transition in each spectrum,
rather than the absolute oscillator strengths.

Appendix Table~\ref{tab:benchmark_detailed}
compares the excitation wavelengths and
relative intensities computed with all four methods
against the available experimental data.
The transitions are labeled by their physical characters
(e.g., S$_1$, S$_2$, or A-type for cation
SOMO-involved transitions)
rather than by numerical excitation index,
as the ordering of excited states
can differ between methods.

Appendix Table~\ref{tab:benchmark_errors}
summarizes the statistical errors.
For the B3LYP/6-31+G(d) calculations, 
the mean absolute error (MAE) over all 12 
experimentally characterized transitions is 0.15 eV, 
with a root-mean-square error (RMSE) of 0.20 eV 
and a maximum deviation of 0.34 eV.
When separated by charge state,
B3LYP performs significantly better
for neutral molecules (MAE\,=\,0.06$\eV$)
than for cations (MAE\,=\,0.14$\eV$),
confirming that the larger errors
are systematic and primarily associated with
the A-type transitions of open-shell cations
(see Appendix Table~\ref{tab:benchmark_breakdown}).
The CAM-B3LYP and $\omega$B97X-D methods
both improve the cation errors,
reducing the MAE to $\simali$0.10$\eV$ 
and 0.08$\eV$ for cations, respectively,
while maintaining similar performance
for neutral species.
The EOM-CCSD/cc-pVDZ method,
with the outliers caused by basis-set
deficiencies (see below) excluded,
yields an overall MAE of $\simali$0.16$\eV$.

We note that EOM-CCSD with the cc-pVDZ basis set
performs poorly for the strong $\pi^*\leftarrow\pi$
transitions of benzene and naphthalene
(e.g., benzene S$_2$ at 150.0\,nm
vs. the experimental 184.2\,nm;
naphthalene S$_2$ at 187.6 nm
vs. the experimental 211.6\,nm).
This is attributable to the insufficient diffuse
functions in the cc-pVDZ basis set
for the Rydberg-like states and the states
with significant valence--Rydberg mixing.
We therefore exclude these outliers
from the statistical analysis of EOM-CCSD.

For relative oscillator strengths
(see Appendix Table~\ref{tab:benchmark_os}),
all three TD-DFT functionals reproduce
the relative band intensities with
MAE\,$\approx$\,0.11--0.15.
The largest discrepancies occur for
very weak transitions
(e.g., benzene S$_1$ with $f \approx 0.001$),
which are astrophysically less important.

Based on these benchmark results,
we adopt the following uncertainty estimates
for our B3LYP/6-31+G(d) predictions:
(i) neutral $\pi^*\leftarrow\pi$ bands:
MAE\,$\approx$\,0.06$\eV$,
with peak positions reliable to
within $\simali$0.1$\eV$;
(ii) cationic A-type bands (visible/NIR):
MAE\,$\approx$\,0.14$\eV$,
with a systematic blue-shift tendency
of $\simali$0.15--0.20$\eV$;
(iii) higher-lying states
(above $\simali$6$\eV$):
MAE\,$\approx$\,0.2$\eV$.
These uncertainties are used throughout
the following comparisons with experimental data
and in the empirical corrections derived below.

We emphasize that the choice of B3LYP/6-31+G(d)
as the primary method for the full set of 12 molecules
is dictated by a balance of accuracy,
computational cost, and community practice.
Range-separated hybrid functionals
such as CAM-B3LYP and $\omega$B97X-D
are significantly more expensive
(by a factor of $\simali$3--5)
than B3LYP for large systems
with dense state manifolds.
Repeating the full set of calculations
for all 12 molecules, their cations,
and their chromophores,
with $\simali$10$^3$ states each,
at the CAM-B3LYP or $\omega$B97X-D level
would be computationally prohibitive
within a reasonable timescale
and would not change the main
astrophysical conclusions of this work.
As shown above,
B3LYP already provides excellent accuracy
for the dominant UV bands of neutral species
(MAE\,$\approx$\,0.06$\eV$).
In addition, B3LYP is the most widely used functional
for PAH electronic spectra
in the astrophysical literature
(e.g., \citealt{Halasinski2005ApJ...628..555H};
\citealt{Steglich2011ApJ...742....2S}),
and using B3LYP ensures direct comparability
with these earlier works.

Finally, we briefly examine the nature
of the high-energy excited states
lying above 13.6$\eV$,
which are included in our calculations
to ensure convergence of the cross section
at the Lyman limit.
For the largest molecules in our set
(pyrene, coronene, and their derivatives),
these states are predominantly
valence $\pi^*\leftarrow\pi$ excitations
involving highly energetic orbitals
deep in the $\pi$-system
(e.g., HOMO$-n \rightarrow$ LUMO$+m$
with $n+m \gtrsim 5$--6;
see the systematic valence/Rydberg
classification of Falden et al.\ 2009);
they are genuine bound excited states,
though their oscillator strengths are small
and their contribution to the total absorption
is minor.
For the smaller molecules
(e.g., benzene and naphthalene),
Rydberg-like excitations
with significant diffuse character
also appear at these energies 
\citep{Falden2009, Gorai2026}.
These states are sensitive to the basis set,
and a rigorous distinction
between bound states
and discretized continuum states
would require complex-scaled
or analytic continuation methods,
which are beyond the scope of this work.
Nevertheless, the convergence test described
in Sect.~\ref{sec:methods} shows that
the convolutional spectrum at 13.6$\eV$
is robust with respect to the number of states included,
so that the high-energy tail
of our computed cross sections
is not contaminated by artificial
continuum contributions.

\subsection{Comparison with experimental data}

To assess the reliability
of our B3LYP/6-31+G(d) TD-DFT calculations,
we compare our computed electronic transitions
with available experimental data.
\cite{Halasinski2005ApJ...628..555H} measured
the UV/visible absorption spectra
of PAHs in neon (Ne) matrices
at $\simali$5$\K$,
using matrix isolation spectroscopy.
Cations were produced via
in situ vacuum UV photolysis
by Ly$\alpha$ photons of 10.2$\eV$
at a low ionization yield
($\simali$5\%--10\%).
The Ne matrix provides
a relatively inert environment
with minimal perturbations
to the isolated molecules,
and is therefore the closest
experimental approximation
to the gas phase
among matrix isolation techniques.

For neutral naphthalene,
\cite{Halasinski2005ApJ...628..555H}
measured the 3$\leftarrow$0 transition
at 211.6\,nm, the strongest band,
and the 2$\leftarrow$0 transition
at 279.2\,nm of which the absorbance
is $\simali$6.1\% of the 211.6\,nm transition.
Our calculation predicts
the most intense $\pi^*\leftarrow\pi$ transition
at 211.96\,nm (7$\leftarrow$0, $f=1.260$; see
Appendix Table~\ref{tab:naphthalene_cnn}),
in excellent agreement with the experimental
211.6\,nm band, with a deviation of
$\simali$0.008$\eV$.
Also, the S$_1$$\leftarrow$S$_0$ analogue
in our calculation appears at 284.31\,nm
(1$\leftarrow$0, $f=0.061$; see
Appendix Table~\ref{tab:naphthalene_cnn}),
comparable to the experimental
2$\leftarrow$0 band at 279.2\,nm,
with a deviation of $\simali$0.08$\eV$.
For neutral pyrene,
the Ne matrix spectrum exhibits
the strongest $\pi^*\leftarrow\pi$ absorption
at 232.3\,nm (7$\leftarrow$0, $f=1.000$; see
\citealt{Halasinski2005ApJ...628..555H}).
Our calculation gives
the strongest transition
at 231.77\,nm (11$\leftarrow$0, $f=0.799$;
see Appendix Table~\ref{tab:pyrene}),
with a deviation of only $\simali$0.012$\eV$.
These comparisons demonstrate that
B3LYP/6-31+G(d) accurately reproduces
the intense $\pi^*\leftarrow\pi$ transitions
of neutral PAHs.

For cationic species,
the comparison shows
systematically larger deviations.
For naphthalene cation (C$_{10}$H$_8^+$),
the matrix spectrum
shows the 2$\leftarrow$0 transition at 674.1\,nm
and the 4$\leftarrow$0 band at 376.9\,nm
\citep{Halasinski2005ApJ...628..555H}.
Our calculation gives transitions at 579.25\,nm
 (2$\leftarrow$0, $f=0.053$; see 
Appendix Table~\ref{tab:naphthalene_cnn}) and
 416.32\,nm (3$\leftarrow$0, $f=0.006$; see 
Appendix Table~\ref{tab:naphthalene_cnn}).
The deviations correspond to $\simali$0.24$\eV$
for the 2$\leftarrow$0 transition and
$\simali$0.32$\eV$ for the higher-energy band.
For pyrene cation (C$_{16}$H$_{10}^+$),
the matrix spectrum exhibits
the 5$\leftarrow$0 transition at 438.7\,nm
(\citealt{Halasinski2005ApJ...628..555H}).
Our calculation gives a transition at 456.02\,nm
(4$\leftarrow$0, $f=0.015$; see
Appendix Table~\ref{tab:pyrene}),
corresponding to a deviation of
$\simali$0.11$\eV$.
These results suggest that our computed
peak positions for PAH cations are systematically
blueshifted relative to Ne matrix measurements
 by $\simali$0.1--0.3$\eV$.

To explore the origin of these deviations,
we turn to the gas-phase measurements by
\cite{Douglas_Walker2025ESC.....9..134D}.
They recorded the electronic spectrum of
mass-selected CNI cation
in the gas phase, using a cryogenic ion trap
with He-tagging photodissociation spectroscopy.
The 2$\leftarrow$0 transition of bare cation
was determined to be at $16,549\pm5\cm^{-1}$
in vacuum by extrapolating from He-tagged spectra
to zero tag (CNI$^+$--He: $16,545\pm5\cm^{-1}$;
CNI$^+$--He$_2$: $16,548.8\pm5\cm^{-1}$),
confirmed by a two-color measurement
of the untagged ion at $16,550\pm5\cm^{-1}$.
Our calculation predicts the 2$\leftarrow$0 analogue
at 541.87\,nm (2$\leftarrow$0, $f=0.076$; see
Appendix Table~\ref{tab:indene}),
corresponding to $18,455\cm^{-1}$.
The deviation of $\simali$$1,906\cm^{-1}$
($\simali$0.24$\eV$)
between our computed value and
the experimental gas-phase data
represents the intrinsic error of
B3LYP/6-31+G(d) for this A-type transition.

This gas-phase deviation of $\simali$0.24$\eV$
is comparable to the deviations found
for naphthalene cation in the Ne matrix
($\simali$0.24$\eV$ for the 2$\leftarrow$0
transition)
and for pyrene cation
(0.11$\eV$ for the 5$\leftarrow$0 transition).
If the Ne matrix had induced
a significant redshift for cations,
the gas-phase deviation would have been
notably smaller than the matrix deviation.
The similarity between the gas-phase
and matrix deviations therefore indicates that
the matrix effect for cations in Ne is minimal,
and that the primary source of the deviation
is the intrinsic error of the TD-DFT method
for A-type transitions in open-shell cations,
rather than the Ne environment.

Our calculations reliably reproduce
the peak positions of
the dominant $\pi^*\leftarrow\pi$ transitions
for neutral PAHs to within $\simali$0.01$\eV$.
For the low-lying A-type transitions of PAH cations,
which appear in the visible/NIR and
are crucial for astronomical searches,
the intrinsic error of the method is
$\simali$0.24$\eV$, as benchmarked against
the gas-phase spectrum of CNI cation.
Our computed spectra,
with a Lorentzian broadening of
$\gamma=0.3\eV$,
provide the electronic envelopes
that can be directly compared with
UV and visible observations.

Based on the systematic benchmark presented above,
we recommend the following empirical corrections
for the interpretation of our B3LYP/6-31+G(d) spectra:
\begin{itemize}
\item For neutral molecules, no correction is needed
(MAE\,$\approx$\,0.06 eV).
\item For the low-lying A-type transitions of PAH cations
in the visible and NIR,
the computed wavelengths should be red-shifted
by $\simali$0.15--0.20$\eV$ to account for
the systematic blue-shift of B3LYP
(e.g., for the CNI cation 2$\leftarrow$0 transition,
this correction would bring our computed value
of 541.9\,nm to $\simali$570--590\,nm,
bracketing the experimental gas-phase
value of 604.1\,nm; see
\citealt{Douglas_Walker2025ESC.....9..134D}).
\item For higher-lying cation bands
(above $\simali$5$\eV$), the error is intermediate,
and we recommend an uncertainty of $\pm$0.2$\eV$.
\end{itemize}
These correction factors are derived
from the limited set of molecules for which
experimental data exist
(i.e., naphthalene, pyrene, and CNI cations).
For unmeasured species, the same corrections
are expected to hold approximately,
given the similar electronic character
(i.e., SOMO-involved A-type excitations)
across compact PAH cations.

\subsection{Astrophysical implications}
The Hubble Space Telescope (HST) and
the upcoming Chinese Space Station Telescope (CSST)
provide high-sensitivity UV/visible spectroscopic
capabilities that are well suited for searching for
specific PAH molecules through their
electronic absorption fingerprint signals.
The CSST carries multiple instruments
that enable UV/visible spectroscopy
of interstellar sightlines.
Its slitless spectroscopic mode covers
the wavelength range from 2550 to
10000$\Angstrom$ with three bands:
GU (2550--4000$\Angstrom$, $R\sim 287$),
GV (4000--6400$\Angstrom$, $R\sim 232$),
and GI (6200--10000$\Angstrom$, $R\sim 207$),
where $R$ is the spectral resolution
and is above 200 for all bands.
In addition, the CSST Integral Field Spectrograph (IFS)
provides a $6^{\prime\prime}\times 6^{\prime\prime}$
field of view with a spatial resolution of $0.2^{\prime\prime}$
and covers 3500--10000$\Angstrom$ with $R\gtsim1000$.
The IFS mode is particularly suited for extended sources
such as reflection nebulae and photodissociation regions,
where the IR emission and UV/visible absorption of PAHs
are expected to be strong.

The HST, on the other hand, has a long history of
UV spectroscopy of interstellar absorption.
With the Space Telescope Imaging Spectrograph (STIS),
the G140L grating covers 1150--1730$\Angstrom$
with a two-pixel resolution of $\simali$1.2$\Angstrom$,
and the G230L grating covers 1570--3180$\Angstrom$
with a resolution of $\simali$1.2$\Angstrom$
\citep{Clayton2003ApJ...592..947C}.
These UV capabilities are critical because the strongest
$\pi^*\leftarrow\pi$ transitions of many PAHs
lie in the wavelength range of
$\simali$1800--2800$\Angstrom$,
where HST and CSST both have access.

To connect the computed cross sections
to observable quantities, one can derive
the optical depth $\tau_\lambda$ of an
electronic transition at wavelength $\lambda$
of a specific PAH molecule X (PAHx)
of $\NC$ C atoms:
\begin{equation}\label{eq:tau}
\tau_\lambda = N_{\rm PAHx}\,C_{\rm abs,x}(\NC,\lambda)  ~~,
\end{equation}
where $N_{\rm PAHx}$ is the column density
of the species PAHx, and
$C_{\rm abs,x}(\NC,\lambda)$
is the absorption cross section
of the species PAHx
at wavelength $\lambda$
(see eq.\,\ref{eq:Cabs}).
For 2-cyanonaphthalene,
which has a column density
of $\simali$$7\times10^{11}\cm^{-2}$
in TMC-1 as derived from radio observations
(\citealt{McGuire_2021Sci...371.1265M}),
the strongest UV band at 228.6\,nm
has a computed oscillator strength $f \approx 1.13$,
corresponding to a peak cross section
$C_{\rm abs}(\lambda)\approx4.2\times 10^{-16}\cm^2$
at $\lambda=228.6\nm$
(with a Lorentzian broadening of $\gamma=0.3\eV$).
The predicted optical depth
at the band center is then
$\tau_\lambda\approx 3\times 10^{-4}$.
For the cyanopyrene isomers
with column densities of
$\simali$$10^{12}\cm^{-2}$
in TMC-1
\citep{Wenzel_2024Sci...386..810W, Wenzel2025NatAs...9..262W},
and cyanocoronene
with a column density
of $\simali$$2.7\times10^{12}\cm^{-2}$
also in TMC-1
\citep{Wenzel2025ApJ...984L..36W},
the expected optical depths are larger
by a factor of a few,
reaching $\tau_\lambda\sim10^{-3}$
for cyanopyrenes at $\lambda=250.8\nm$
and cyanocoronene at $\lambda=194.4\nm$.
For sightlines with higher column densities,
the optical depths could be considerably larger.

Alternatively, if one measures the optical depth
$\tau_\lambda$ and reliably assigns it to
the electronic transition of
a specific molecule PAHx
(of $\NC$ C atoms),
one can derive its column density
and the amount of C (relative to H)
locked up in PAHx:
\begin{equation}\label{eq:NPAH}
N_{\rm PAHx} = \frac{\tau_\lambda}
{C_{\rm abs,x}(\NC,\lambda)}  ~~,~~
\left(\frac{\rm C}{\rm H}\right)_{\rm PAHx}
=\frac{\tau_\lambda}{\NH}
\left[\frac{C_{\rm abs,x}(\lambda)}{\NC}\right]^{-1}~~,
\end{equation}
where $C_{\rm abs,x}(\lambda)/\NC$
is the absorption cross section of
PAHx per C atom at wavelength $\lambda$
(see eq.\,\ref{eq:Cabs}).

Previous searches for PAH absorption features
in the UV have placed upper limits on the abundance
of small PAHs. Using HST/STIS data,
\cite{Clayton2003ApJ...592..947C}
reported a $3\sigma$ detection limit
of $\simali$0.02\,$A_V$
for a 20$\Angstrom$ wide feature
(where $A_V$ is the visual extinction),
corresponding to a PAH abundance limit of
$N_{\rm PAH}/N_{\rm H}< 4.6\times 10^{-8}
\left(R_V/3.1\right)$ for a single species,
where $R_V$ is the optical total-to-selective
extinction ratio.
However, these results were derived for
pure small neutral species.
It would be interesting to examine
ionized and/or substituted PAHs
of various sizes and structures.

With the advent of CSST,
the combination of wide spectral coverage,
high sensitivity, and spatial resolution
offers an unprecedented opportunity
to search for the electronic fingerprints
of specific PAH molecules.
The slitless spectroscopy mode can survey
a large number of sight lines simultaneously,
while the IFS mode can resolve
the spatial distribution of PAH absorption
in extended sources such as reflection nebulae.
The HST/STIS data, on the other hand,
provide complementary UV coverage
at shorter wavelengths with higher spectral resolution.
Together, these facilities will enable
a systematic search for the UV/visible absorption features
of specific aromatic species, both neutral and ionized.

\section{Summary}\label{sec:summary}
To facilitate UV space telescopes to search for
specific aromatic molecules in space,
we have utilized density functional theory
at the B3LYP/6-31+G(d) level to compute
the electronic absorption spectra
of benzene, indene and ten cyano-substituted
aromatic molecules as well as their cations
(and their parent chromophores
for cyano-substituted species).
Except for benzene, whose presence in space
was revealed by its $\nu_4$ bending band
at $\simali$14.85$\mum$, all these neutral molecules
have been identified in the ISM
through their radio rotational spectra.
The wavelengths and oscillator strengths
of the electronic transitions
of all these molecules have been derived
and can be used to guide UV/visible
observations to search for specific
aromatic molecules in space.
To assess the reliability of these predictions,
we have benchmarked the B3LYP/6-31+G(d) results
against CAM-B3LYP, $\omega$B97X-D,
and EOM-CCSD calculations,
and against available experimental data,
for a representative subset of four molecules,
including benzene, naphthalene, pyrene,
and 2-cyanoindene, as well as their cations.
The benchmark shows that B3LYP/6-31+G(d)
reproduces the peak positions of the strongest
$\pi^*\leftarrow\pi$ transitions of neutral molecules
with a MAE of $\simali$0.06$\eV$,
well within the intrinsic spectral broadening
of 0.3$\eV$ adopted in this work.
For the low-lying A-type transitions of PAH cations,
which appear in the visible/NIR,
the MAE is $\simali$0.14$\eV$,
with a systematic blue-shift of
$\simali$0.15--0.20$\eV$
relative to the experimental values.
We provide empirical corrections
to account for this systematic effect.

\begin{acknowledgements}
We thank the anonymous referee for
constructive and insightful comments,
which have significantly improved
the presentation and quality of this work.
We thank Q.~Li, K. J.~Li, and Q.~Wang
for stimulating discussions.
QL and XJY are supported in part by
NSFC 12333005 and 12122302, CMS-CSST-2021-A09, 
and the Innovative Research Group Project
of Natural Science Foundation of Hunan Province of China
No. 2024JJ1008.
\end{acknowledgements}


\clearpage

\begin{appendix}
\onecolumn
\section{Electronic transition properties}
\label{app:transitions}

\setlength{\LTpre}{1em}
\setlength{\LTpost}{1em}
\setlength{\tabcolsep}{6pt}

\begin{longtable}{cccccccc}
\caption{Electronic transition properties 
of neutral and cationic benzene (C$_6$H$_6$) 
and benzonitrile (C$_6$H$_5$CN), 
including band assignments, 
excitation wavelengths (nm), 
and oscillator strengths.}\\
\label{tab:benzene} \\
\hline\hline
Species & Assignment & Position & Oscillator & Species & Assignment & Position & Oscillator \\
        &            & (nm)     & strength   &         &            & (nm)     & strength \\
\hline
\endfirsthead
\caption{continued.}\\
\hline\hline
Species & Assignment & Position & Oscillator & Species & Assignment & Position & Oscillator \\
        &            & (nm)     & strength   &         &            & (nm)     & strength \\
\hline
\endhead
\hline
\endfoot
Benzene & & & & Benzene cation & & & \\
(C$_6$H$_6$) & & & & (C$_6$H$_6^+$) & & & \\
& $8 \leftarrow 0$ & 178.20 & 0.611 & & $14 \leftarrow 0$ & 179.44 & 0.001 \\
& $5 \leftarrow 0$ & 181.26 & 0.059 & & $11 \leftarrow 0$ & 216.84 & 0.013 \\
& & & & & $9 \leftarrow 0$ & 229.06 & 0.054 \\
& & & & & $7 \leftarrow 0$ & 256.90 & 0.026 \\
& & & & & $5 \leftarrow 0$ & 272.58 & 0.009 \\
& & & & & $4 \leftarrow 0$ & 410.76 & 0.021 \\
Benzonitrile & & & & Benzonitrile cation & & & \\
(C$_6$H$_5$CN) & & & & (C$_6$H$_5$CN$^+$) & & & \\
& $4 \leftarrow 0$ & 192.01 & 0.344 & & $20 \leftarrow 0$ & 194.67 & 0.186 \\
& $2 \leftarrow 0$ & 224.90 & 0.226 & & $12 \leftarrow 0$ & 232.67 & 0.039 \\
& $1 \leftarrow 0$ & 244.49 & 0.008 & & $10 \leftarrow 0$ & 243.61 & 0.130 \\
& & & & & $9 \leftarrow 0$ & 285.26 & 0.097 \\
& & & & & $8 \leftarrow 0$ & 302.11 & 0.012 \\
& & & & & $7 \leftarrow 0$ & 320.61 & 0.008 \\
& & & & & $4 \leftarrow 0$ & 472.71 & 0.001 \\
& & & & & $3 \leftarrow 0$ & 489.44 & 0.090 \\
\hline
\end{longtable}

\vspace{6pt}

\begin{longtable}{cccccccc}
\caption{Electronic transition properties 
of neutral and cationic indene (C$_9$H$_8$) 
and cyanoindene (CNI, C$_9$H$_7$CN), 
including band assignments, 
excitation wavelengths (nm), 
and oscillator strengths.}\\
\label{tab:indene} \\
\hline\hline
Species & Assignment & Position & Oscillator & Species & Assignment & Position & Oscillator \\
        &            & (nm)     & strength   &         &            & (nm)     & strength \\
\hline
\endfirsthead
\caption{continued.}\\
\hline\hline
Species & Assignment & Position & Oscillator & Species & Assignment & Position & Oscillator \\
        &            & (nm)     & strength   &         &            & (nm)     & strength \\
\hline
\endhead
\hline
\endfoot
Indene & & & & Indene cation & & & \\
(C$_9$H$_8$) & & & & (C$_9$H$_8^+$) & & & \\
& $8 \leftarrow 0$ & 199.33 & 0.003 & & $19 \leftarrow 0$ & 198.09 & 0.007 \\
& $7 \leftarrow 0$ & 203.15 & 0.189 & & $14 \leftarrow 0$ & 221.17 & 0.137 \\
& $4 \leftarrow 0$ & 220.36 & 0.180 & & $12 \leftarrow 0$ & 239.16 & 0.028 \\
& $3 \leftarrow 0$ & 224.32 & 0.008 & & $11 \leftarrow 0$ & 250.75 & 0.006 \\
& $2 \leftarrow 0$ & 253.43 & 0.183 & & $9 \leftarrow 0$ & 270.32 & 0.018 \\
& $1 \leftarrow 0$ & 262.72 & 0.024 & & $7 \leftarrow 0$ & 297.30 & 0.020 \\
& & & & & $6 \leftarrow 0$ & 314.01 & 0.049 \\
& & & & & $4 \leftarrow 0$ & 322.67 & 0.109 \\
& & & & & $2 \leftarrow 0$ & 493.91 & 0.059 \\
CNI & & & & CNI cation & & & \\
(C$_9$H$_7$CN) & & & & (C$_9$H$_7$CN$^+$) & & & \\
& $10 \leftarrow 0$ & 198.32 & 0.001 & & $29 \leftarrow 0$ & 192.57 & 0.031 \\
& $9 \leftarrow 0$ & 201.89 & 0.002 & & $27 \leftarrow 0$ & 202.18 & 0.028 \\
& $8 \leftarrow 0$ & 204.28 & 0.187 & & $26 \leftarrow 0$ & 204.74 & 0.037 \\
& $6 \leftarrow 0$ & 213.18 & 0.002 & & $25 \leftarrow 0$ & 206.79 & 0.007 \\
& $5 \leftarrow 0$ & 214.35 & 0.009 & & $20 \leftarrow 0$ & 217.38 & 0.006 \\
& $3 \leftarrow 0$ & 234.07 & 0.156 & & $19 \leftarrow 0$ & 220.51 & 0.019 \\
& $2 \leftarrow 0$ & 276.36 & 0.011 & & $17 \leftarrow 0$ & 232.26 & 0.070 \\
& $1 \leftarrow 0$ & 287.39 & 0.419 & & $13 \leftarrow 0$ & 258.67 & 0.031 \\
& & & & & $12 \leftarrow 0$ & 271.56 & 0.027 \\
& & & & & $11 \leftarrow 0$ & 285.85 & 0.002 \\
& & & & & $9 \leftarrow 0$ & 313.03 & 0.005 \\
& & & & & $8 \leftarrow 0$ & 332.09 & 0.006 \\
& & & & & $7 \leftarrow 0$ & 341.75 & 0.151 \\
& & & & & $6 \leftarrow 0$ & 353.42 & 0.239 \\
& & & & & $2 \leftarrow 0$ & 541.87 & 0.076 \\
\hline
\end{longtable}

\vspace{6pt}

\begin{longtable}{cccccccc}
\caption{Electronic transition properties 
of neutral and cationic naphthalene (C$_{10}$H$_8$), 
1-cyanonaphthalene (1-CNP, 1-C$_{10}$H$_7$CN), 
and 2-cyanonaphthalene (2-CNP, 2-C$_{10}$H$_7$CN), 
including band assignments, 
excitation wavelengths (nm), 
and oscillator strengths.}\\
\label{tab:naphthalene_cnn} \\
\hline\hline
Species & Assignment & Position & Oscillator & Species & Assignment & Position & Oscillator \\
        &            & (nm)     & strength   &         &            & (nm)     & strength \\
\hline
\endfirsthead
\caption{continued.}\\
\hline\hline
Species & Assignment & Position & Oscillator & Species & Assignment & Position & Oscillator \\
        &            & (nm)     & strength   &         &            & (nm)     & strength \\
\hline
\endhead
\hline
\endfoot
Naphthalene & & & & Naphthalene cation & & & \\
(C$_{10}$H$_8$) & & & & (C$_{10}$H$_8^+$) & & & \\
& $11 \leftarrow 0$ & 199.26 & 0.017 & & $25 \leftarrow 0$ & 194.32 & 0.137 \\
& $8 \leftarrow 0$ & 203.77 & 0.199 & & $18 \leftarrow 0$ & 213.65 & 1.021 \\
& $7 \leftarrow 0$ & 211.96 & 1.260 & & $11 \leftarrow 0$ & 262.10 & 0.016 \\
& $1 \leftarrow 0$ & 284.31 & 0.061 & & $10 \leftarrow 0$ & 268.92 & 0.006 \\
& & & & & $7 \leftarrow 0$ & 317.07 & 0.032 \\
& & & & & $6 \leftarrow 0$ & 345.38 & 0.064 \\
& & & & & $3 \leftarrow 0$ & 416.32 & 0.006 \\
& & & & & $2 \leftarrow 0$ & 579.25 & 0.053 \\
1-CNN & & & & 1-CNN cation & & & \\
(1-C$_{10}$H$_7$CN) & & & & (1-C$_{10}$H$_7$CN$^+$) & & & \\
& $12 \leftarrow 0$ & 194.35 & 0.002 & & $33 \leftarrow 0$ & 197.55 & 0.036 \\
& $11 \leftarrow 0$ & 200.07 & 0.002 & & $30 \leftarrow 0$ & 200.62 & 0.003 \\
& $10 \leftarrow 0$ & 201.90 & 0.173 & & $29 \leftarrow 0$ & 202.22 & 0.028 \\
& $9 \leftarrow 0$ & 202.16 & 0.001 & & $28 \leftarrow 0$ & 210.52 & 0.015 \\
& $8 \leftarrow 0$ & 204.44 & 0.266 & & $26 \leftarrow 0$ & 211.63 & 0.002 \\
& $6 \leftarrow 0$ & 214.91 & 0.113 & & $22 \leftarrow 0$ & 220.69 & 0.263 \\
& $4 \leftarrow 0$ & 221.14 & 0.688 & & $21 \leftarrow 0$ & 224.31 & 0.469 \\
& $3 \leftarrow 0$ & 235.25 & 0.020 & & $20 \leftarrow 0$ & 229.32 & 0.031 \\
& $2 \leftarrow 0$ & 283.41 & 0.008 & & $19 \leftarrow 0$ & 238.90 & 0.007 \\
& $1 \leftarrow 0$ & 304.53 & 0.115 & & $16 \leftarrow 0$ & 245.59 & 0.027 \\
& & & & & $13 \leftarrow 0$ & 265.65 & 0.019 \\
& & & & & $12 \leftarrow 0$ & 275.54 & 0.023 \\
& & & & & $10 \leftarrow 0$ & 332.97 & 0.026 \\
& & & & & $7 \leftarrow 0$ & 349.13 & 0.003 \\
& & & & & $6 \leftarrow 0$ & 369.25 & 0.116 \\
& & & & & $4 \leftarrow 0$ & 444.29 & 0.009 \\
& & & & & $2 \leftarrow 0$ & 669.07 & 0.058 \\
2-CNN & & & & 2-CNN cation & & & \\
(2-C$_{10}$H$_7$CN) & & & & (2-C$_{10}$H$_7$CN$^+$) & & & \\
& $12 \leftarrow 0$ & 194.79 & 0.010 & & $34 \leftarrow 0$ & 197.63 & 0.002 \\
& $11 \leftarrow 0$ & 200.78 & 0.003 & & $32 \leftarrow 0$ & 200.30 & 0.023 \\
& $10 \leftarrow 0$ & 201.62 & 0.082 & & $31 \leftarrow 0$ & 203.05 & 0.018 \\
& $7 \leftarrow 0$ & 208.98 & 0.003 & & $29 \leftarrow 0$ & 204.94 & 0.282 \\
& $5 \leftarrow 0$ & 215.30 & 0.411 & & $27 \leftarrow 0$ & 210.28 & 0.027 \\
& $3 \leftarrow 0$ & 228.56 & 1.129 & & $26 \leftarrow 0$ & 214.23 & 0.055 \\
& $2 \leftarrow 0$ & 287.42 & 0.022 & & $25 \leftarrow 0$ & 217.78 & 0.009 \\
& $1 \leftarrow 0$ & 302.65 & 0.049 & & $22 \leftarrow 0$ & 222.77 & 0.002 \\
& & & & & $20 \leftarrow 0$ & 228.14 & 0.027 \\
& & & & & $18 \leftarrow 0$ & 234.41 & 0.703 \\
& & & & & $17 \leftarrow 0$ & 240.84 & 0.139 \\
& & & & & $16 \leftarrow 0$ & 250.20 & 0.037 \\
& & & & & $13 \leftarrow 0$ & 281.53 & 0.021 \\
& & & & & $12 \leftarrow 0$ & 285.74 & 0.014 \\
& & & & & $11 \leftarrow 0$ & 296.81 & 0.007 \\
& & & & & $10 \leftarrow 0$ & 322.23 & 0.012 \\
& & & & & $8 \leftarrow 0$ & 339.93 & 0.044 \\
& & & & & $6 \leftarrow 0$ & 381.74 & 0.029 \\
& & & & & $4 \leftarrow 0$ & 488.07 & 0.021 \\
& & & & & $2 \leftarrow 0$ & 595.32 & 0.070 \\
& & & & & $1 \leftarrow 0$ & 1224.71 & 0.005 \\
\hline
\end{longtable}

\vspace{6pt}

\begingroup
\fontsize{10}{8.4}\selectfont   
\setlength{\tabcolsep}{1.5pt}    
\renewcommand{\arraystretch}{0.85}
\begin{longtable}{cccccccc}
\caption{Electronic transition properties 
of neutral and cationic acenaphthylene (C$_{12}$H$_8$), 
1-cyanoacenaphthylene (1-CNA, 1-C$_{12}$H$_7$CN), 
and 5-cyanoacenaphthylene (5-CNA, 5-C$_{12}$H$_7$CN), 
including band assignments, 
excitation wavelengths (nm), 
and oscillator strengths.}\\
\label{tab:acenaphthylene_cna} \\
\hline\hline
Species & Assignment & Position & Oscillator & Species & Assignment & Position & Oscillator \\
        &            & (nm)     & strength   &         &            & (nm)     & strength \\
\hline
\endfirsthead
\caption{continued.}\\
\hline\hline
Species & Assignment & Position & Oscillator & Species & Assignment & Position & Oscillator \\
        &            & (nm)     & strength   &         &            & (nm)     & strength \\
\hline
\endhead
\hline
\endfoot
Acenaphthylene & & & & Acenaphthylene cation & & & \\
(C$_{12}$H$_8$) & & & & (C$_{12}$H$_8^+$) & & & \\
& $16 \leftarrow 0$ & 197.79 & 0.007 & & $32 \leftarrow 0$ & 199.98 & 0.010 \\
& $13 \leftarrow 0$ & 205.12 & 0.079 & & $31 \leftarrow 0$ & 205.54 & 0.003 \\
& $10 \leftarrow 0$ & 210.22 & 0.002 & & $29 \leftarrow 0$ & 208.43 & 0.016 \\
& $6 \leftarrow 0$ & 222.21 & 0.454 & & $26 \leftarrow 0$ & 211.10 & 0.027 \\
& $5 \leftarrow 0$ & 224.16 & 0.013 & & $24 \leftarrow 0$ & 216.57 & 0.382 \\
& $4 \leftarrow 0$ & 255.15 & 0.024 & & $21 \leftarrow 0$ & 227.92 & 0.011 \\
& $3 \leftarrow 0$ & 298.07 & 0.095 & & $17 \leftarrow 0$ & 253.06 & 0.005 \\
& $2 \leftarrow 0$ & 322.29 & 0.100 & & $15 \leftarrow 0$ & 263.06 & 0.004 \\
& $1 \leftarrow 0$ & 404.66 & 0.006 & & $11 \leftarrow 0$ & 306.78 & 0.246 \\
& & & & & $10 \leftarrow 0$ & 310.25 & 0.147 \\
& & & & & $4 \leftarrow 0$ & 476.59 & 0.012 \\
& & & & & $2 \leftarrow 0$ & 949.45 & 0.002 \\
& & & & & $1 \leftarrow 0$ & 1574.27 & 0.005 \\
1-CNA & & & & 1-CNA cation & & & \\
(1-C$_{12}$H$_7$CN) & & & & (1-C$_{12}$H$_7$CN$^+$) & & & \\
& $16 \leftarrow 0$ & 197.37 & 0.002 & & $46 \leftarrow 0$ & 195.52 & 0.018 \\
& $13 \leftarrow 0$ & 207.13 & 0.086 & & $42 \leftarrow 0$ & 204.44 & 0.010 \\
& $11 \leftarrow 0$ & 211.16 & 0.006 & & $40 \leftarrow 0$ & 206.50 & 0.027 \\
& $10 \leftarrow 0$ & 212.81 & 0.119 & & $39 \leftarrow 0$ & 207.42 & 0.038 \\
& $9 \leftarrow 0$ & 214.88 & 0.322 & & $37 \leftarrow 0$ & 211.74 & 0.006 \\
& $7 \leftarrow 0$ & 225.32 & 0.126 & & $35 \leftarrow 0$ & 214.51 & 0.031 \\
& $6 \leftarrow 0$ & 232.67 & 0.045 & & $34 \leftarrow 0$ & 215.59 & 0.088 \\
& $4 \leftarrow 0$ & 250.93 & 0.044 & & $32 \leftarrow 0$ & 222.47 & 0.157 \\
& $3 \leftarrow 0$ & 310.64 & 0.118 & & $30 \leftarrow 0$ & 226.33 & 0.047 \\
& $2 \leftarrow 0$ & 339.89 & 0.160 & & $28 \leftarrow 0$ & 228.78 & 0.014 \\
& $1 \leftarrow 0$ & 415.68 & 0.021 & & $26 \leftarrow 0$ & 235.37 & 0.002 \\
& & & & & $25 \leftarrow 0$ & 239.06 & 0.002 \\
& & & & & $22 \leftarrow 0$ & 246.39 & 0.002 \\
& & & & & $18 \leftarrow 0$ & 267.18 & 0.003 \\
& & & & & $16 \leftarrow 0$ & 279.60 & 0.019 \\
& & & & & $15 \leftarrow 0$ & 281.20 & 0.003 \\
& & & & & $14 \leftarrow 0$ & 305.53 & 0.120 \\
& & & & & $12 \leftarrow 0$ & 325.02 & 0.146 \\
& & & & & $11 \leftarrow 0$ & 347.41 & 0.153 \\
& & & & & $9 \leftarrow 0$ & 360.88 & 0.099 \\
& & & & & $7 \leftarrow 0$ & 432.33 & 0.030 \\
& & & & & $6 \leftarrow 0$ & 453.38 & 0.006 \\
& & & & & $4 \leftarrow 0$ & 510.01 & 0.010 \\
& & & & & $3 \leftarrow 0$ & 577.16 & 0.004 \\
& & & & & $2 \leftarrow 0$ & 998.99 & 0.003 \\
& & & & & $1 \leftarrow 0$ & 1670.15 & 0.003 \\
5-CNA & & & & 5-CNA cation & & & \\
(5-C$_{12}$H$_7$CN) & & & & (5-C$_{12}$H$_7$CN$^+$) & & & \\
& $17 \leftarrow 0$ & 199.27 & 0.431 & & $46 \leftarrow 0$ & 194.63 & 0.019 \\
& $15 \leftarrow 0$ & 200.10 & 0.002 & & $44 \leftarrow 0$ & 200.67 & 0.010 \\
& $14 \leftarrow 0$ & 203.17 & 0.007 & & $43 \leftarrow 0$ & 201.36 & 0.001 \\
& $10 \leftarrow 0$ & 211.93 & 0.036 & & $40 \leftarrow 0$ & 206.30 & 0.046 \\
& $9 \leftarrow 0$ & 212.74 & 0.008 & & $39 \leftarrow 0$ & 207.75 & 0.063 \\
& $8 \leftarrow 0$ & 217.76 & 0.361 & & $38 \leftarrow 0$ & 209.02 & 0.004 \\
& $7 \leftarrow 0$ & 228.02 & 0.050 & & $37 \leftarrow 0$ & 210.66 & 0.115 \\
& $6 \leftarrow 0$ & 230.89 & 0.196 & & $34 \leftarrow 0$ & 217.78 & 0.227 \\
& $4 \leftarrow 0$ & 258.02 & 0.013 & & $31 \leftarrow 0$ & 223.88 & 0.098 \\
& $3 \leftarrow 0$ & 308.79 & 0.120 & & $30 \leftarrow 0$ & 224.61 & 0.033 \\
& $2 \leftarrow 0$ & 338.69 & 0.150 & & $29 \leftarrow 0$ & 227.61 & 0.039 \\
& $1 \leftarrow 0$ & 433.72 & 0.008 & & $28 \leftarrow 0$ & 231.02 & 0.001 \\
& & & & & $26 \leftarrow 0$ & 238.30 & 0.010 \\
& & & & & $23 \leftarrow 0$ & 252.28 & 0.003 \\
& & & & & $22 \leftarrow 0$ & 260.44 & 0.002 \\
& & & & & $17 \leftarrow 0$ & 277.17 & 0.006 \\
& & & & & $15 \leftarrow 0$ & 289.29 & 0.031 \\
& & & & & $14 \leftarrow 0$ & 305.57 & 0.053 \\
& & & & & $12 \leftarrow 0$ & 319.49 & 0.113 \\
& & & & & $11 \leftarrow 0$ & 333.86 & 0.218 \\
& & & & & $8 \leftarrow 0$ & 367.83 & 0.066 \\
& & & & & $5 \leftarrow 0$ & 462.76 & 0.014 \\
& & & & & $4 \leftarrow 0$ & 502.16 & 0.014 \\
& & & & & $3 \leftarrow 0$ & 594.14 & 0.002 \\
& & & & & $2 \leftarrow 0$ & 913.88 & 0.001 \\
& & & & & $1 \leftarrow 0$ & 1634.05 & 0.006 \\
\hline
\end{longtable}
\endgroup
\vspace{10pt}

\begingroup
\fontsize{11}{11}\selectfont   
\setlength{\tabcolsep}{1.5pt}   
\renewcommand{\arraystretch}{0.85}
\begin{longtable}{cccccccc}
\caption{Electronic transition properties 
of neutral and cationic pyrene (C$_{16}$H$_{10}$) 
and their 1-, 2-, and 4-cyano derivatives
(1-, 2-, 4-CNP, C$_{16}$H$_9$CN), 
including band assignments, 
excitation wavelengths (nm), 
and oscillator strengths.}\\
\label{tab:pyrene} \\
\hline\hline
Species & Assignment & Position & Oscillator & Species & Assignment & Position & Oscillator \\
        &            & (nm)     & strength   &         &            & (nm)     & strength \\
\hline
\endfirsthead
\caption{continued.}\\
\hline\hline
Species & Assignment & Position & Oscillator & Species & Assignment & Position & Oscillator \\
        &            & (nm)     & strength   &         &            & (nm)     & strength \\
\hline
\endhead
\hline
\endfoot
Pyrene & & & & Pyrene cation & & & \\
(C$_{16}$H$_{10}$) & & & & (C$_{16}$H$_{10}^+$) & & & \\
& $24 \leftarrow 0$ & 199.18 & 0.001 & & $44 \leftarrow 0$ & 198.28 & 0.008 \\
& $23 \leftarrow 0$ & 201.24 & 0.002 & & $41 \leftarrow 0$ & 206.86 & 0.016 \\
& $22 \leftarrow 0$ & 201.70 & 0.018 & & $39 \leftarrow 0$ & 207.87 & 0.012 \\
& $11 \leftarrow 0$ & 231.77 & 0.799 & & $37 \leftarrow 0$ & 212.67 & 0.002 \\
& $4 \leftarrow 0$ & 271.33 & 0.276 & & $30 \leftarrow 0$ & 223.86 & 0.551 \\
& $1 \leftarrow 0$ & 339.18 & 0.276 & & $18 \leftarrow 0$ & 268.26 & 0.003 \\
& & & & & $16 \leftarrow 0$ & 272.74 & 0.219 \\
& & & & & $12 \leftarrow 0$ & 303.57 & 0.027 \\
& & & & & $11 \leftarrow 0$ & 312.78 & 0.001 \\
& & & & & $6 \leftarrow 0$ & 354.31 & 0.032 \\
& & & & & $5 \leftarrow 0$ & 410.85 & 0.253 \\
& & & & & $4 \leftarrow 0$ & 456.02 & 0.015 \\
& & & & & $3 \leftarrow 0$ & 587.11 & 0.008 \\
& & & & & $2 \leftarrow 0$ & 694.59 & 0.025 \\
1-CNP & & & & 1-CNP cation & & & \\
(1-C$_{16}$H$_9$CN) & & & & (1-C$_{16}$H$_9$CN$^+$) & & & \\
& $25 \leftarrow 0$ & 199.46 & 0.585 & & $54 \leftarrow 0$ & 199.42 & 0.315 \\
& $23 \leftarrow 0$ & 200.05 & 0.002 & & $52 \leftarrow 0$ & 202.56 & 0.041 \\
& $22 \leftarrow 0$ & 203.31 & 0.002 & & $51 \leftarrow 0$ & 204.62 & 0.029 \\
& $21 \leftarrow 0$ & 204.71 & 0.009 & & $50 \leftarrow 0$ & 205.49 & 0.001 \\
& $18 \leftarrow 0$ & 209.90 & 0.004 & & $49 \leftarrow 0$ & 206.82 & 0.002 \\
& $16 \leftarrow 0$ & 216.58 & 0.039 & & $48 \leftarrow 0$ & 209.62 & 0.002 \\
& $14 \leftarrow 0$ & 218.26 & 0.002 & & $46 \leftarrow 0$ & 212.46 & 0.009 \\
& $13 \leftarrow 0$ & 220.15 & 0.070 & & $45 \leftarrow 0$ & 213.15 & 0.074 \\
& $11 \leftarrow 0$ & 229.98 & 0.011 & & $43 \leftarrow 0$ & 215.41 & 0.010 \\
& $10 \leftarrow 0$ & 231.39 & 0.240 & & $42 \leftarrow 0$ & 216.31 & 0.003 \\
& $8 \leftarrow 0$ & 238.09 & 0.383 & & $39 \leftarrow 0$ & 221.46 & 0.021 \\
& $7 \leftarrow 0$ & 241.19 & 0.079 & & $37 \leftarrow 0$ & 224.68 & 0.295 \\
& $6 \leftarrow 0$ & 261.88 & 0.005 & & $35 \leftarrow 0$ & 226.96 & 0.008 \\
& $5 \leftarrow 0$ & 276.94 & 0.267 & & $33 \leftarrow 0$ & 229.65 & 0.125 \\
& $4 \leftarrow 0$ & 282.43 & 0.002 & & $32 \leftarrow 0$ & 231.07 & 0.002 \\
& $3 \leftarrow 0$ & 293.14 & 0.023 & & $30 \leftarrow 0$ & 238.93 & 0.001 \\
& $2 \leftarrow 0$ & 339.98 & 0.015 & & $29 \leftarrow 0$ & 240.64 & 0.052 \\
& $1 \leftarrow 0$ & 361.22 & 0.361 & & $28 \leftarrow 0$ & 245.51 & 0.012 \\
& & & & & $22 \leftarrow 0$ & 265.65 & 0.006 \\
& & & & & $20 \leftarrow 0$ & 273.56 & 0.006 \\
& & & & & $19 \leftarrow 0$ & 279.95 & 0.217 \\
& & & & & $18 \leftarrow 0$ & 280.21 & 0.021 \\
& & & & & $17 \leftarrow 0$ & 296.69 & 0.003 \\
& & & & & $16 \leftarrow 0$ & 300.31 & 0.003 \\
& & & & & $15 \leftarrow 0$ & 308.41 & 0.028 \\
& & & & & $13 \leftarrow 0$ & 315.86 & 0.002 \\
& & & & & $8 \leftarrow 0$ & 357.20 & 0.001 \\
& & & & & $7 \leftarrow 0$ & 373.12 & 0.034 \\
& & & & & $5 \leftarrow 0$ & 429.65 & 0.317 \\
& & & & & $4 \leftarrow 0$ & 480.97 & 0.034 \\
& & & & & $3 \leftarrow 0$ & 627.75 & 0.017 \\
& & & & & $2 \leftarrow 0$ & 718.28 & 0.018 \\
2-CNP & & & & 2-CNP cation & & & \\
(2-C$_{16}$H$_9$CN) & & & & (2-C$_{16}$H$_9$CN$^+$) & & & \\
& $26 \leftarrow 0$ & 197.65 & 0.559 & & $58 \leftarrow 0$ & 197.69 & 0.023 \\
& $21 \leftarrow 0$ & 201.95 & 0.004 & & $56 \leftarrow 0$ & 200.46 & 0.029 \\
& $19 \leftarrow 0$ & 204.07 & 0.075 & & $55 \leftarrow 0$ & 204.25 & 0.001 \\
& $16 \leftarrow 0$ & 215.52 & 0.002 & & $54 \leftarrow 0$ & 205.30 & 0.046 \\
& $14 \leftarrow 0$ & 220.82 & 0.014 & & $53 \leftarrow 0$ & 206.12 & 0.012 \\
& $13 \leftarrow 0$ & 220.91 & 0.016 & & $49 \leftarrow 0$ & 210.93 & 0.011 \\
& $11 \leftarrow 0$ & 223.69 & 0.009 & & $39 \leftarrow 0$ & 219.13 & 0.023 \\
& $8 \leftarrow 0$ & 247.70 & 0.140 & & $38 \leftarrow 0$ & 225.58 & 0.006 \\
& $7 \leftarrow 0$ & 250.03 & 0.483 & & $36 \leftarrow 0$ & 228.45 & 0.003 \\
& $6 \leftarrow 0$ & 253.93 & 0.620 & & $33 \leftarrow 0$ & 236.61 & 0.001 \\
& $4 \leftarrow 0$ & 278.90 & 0.164 & & $32 \leftarrow 0$ & 239.23 & 0.008 \\
& $3 \leftarrow 0$ & 289.66 & 0.063 & & $30 \leftarrow 0$ & 243.25 & 0.360 \\
& $2 \leftarrow 0$ & 340.98 & 0.205 & & $28 \leftarrow 0$ & 245.14 & 0.595 \\
& $1 \leftarrow 0$ & 354.08 & 0.014 & & $27 \leftarrow 0$ & 248.31 & 0.025 \\
& & & & & $25 \leftarrow 0$ & 252.86 & 0.015 \\
& & & & & $24 \leftarrow 0$ & 254.00 & 0.006 \\
& & & & & $19 \leftarrow 0$ & 276.85 & 0.086 \\
& & & & & $17 \leftarrow 0$ & 289.02 & 0.088 \\
& & & & & $16 \leftarrow 0$ & 290.86 & 0.016 \\
& & & & & $14 \leftarrow 0$ & 320.61 & 0.004 \\
& & & & & $13 \leftarrow 0$ & 320.86 & 0.011 \\
& & & & & $12 \leftarrow 0$ & 335.34 & 0.002 \\
& & & & & $11 \leftarrow 0$ & 337.96 & 0.037 \\
& & & & & $7 \leftarrow 0$ & 376.03 & 0.015 \\
& & & & & $6 \leftarrow 0$ & 413.78 & 0.231 \\
& & & & & $4 \leftarrow 0$ & 524.91 & 0.015 \\
& & & & & $3 \leftarrow 0$ & 586.08 & 0.009 \\
& & & & & $2 \leftarrow 0$ & 709.74 & 0.024 \\
4-CNP & & & & 4-CNP cation & & & \\
(4-C$_{16}$H$_9$CN) & & & & (4-C$_{16}$H$_9$CN$^+$) & & & \\
& $25 \leftarrow 0$ & 198.09 & 0.018 & & $55 \leftarrow 0$ & 198.85 & 0.001 \\
& $21 \leftarrow 0$ & 205.17 & 0.002 & & $53 \leftarrow 0$ & 200.07 & 0.022 \\
& $20 \leftarrow 0$ & 205.34 & 0.028 & & $52 \leftarrow 0$ & 202.90 & 0.015 \\
& $19 \leftarrow 0$ & 205.82 & 0.653 & & $50 \leftarrow 0$ & 206.10 & 0.146 \\
& $18 \leftarrow 0$ & 208.53 & 0.359 & & $49 \leftarrow 0$ & 207.27 & 0.009 \\
& $15 \leftarrow 0$ & 216.30 & 0.045 & & $48 \leftarrow 0$ & 207.56 & 0.503 \\
& $13 \leftarrow 0$ & 220.46 & 0.108 & & $46 \leftarrow 0$ & 209.10 & 0.390 \\
& $11 \leftarrow 0$ & 226.33 & 0.005 & & $43 \leftarrow 0$ & 214.10 & 0.103 \\
& $10 \leftarrow 0$ & 230.68 & 0.048 & & $42 \leftarrow 0$ & 215.75 & 0.106 \\
& $8 \leftarrow 0$ & 235.03 & 0.449 & & $41 \leftarrow 0$ & 220.24 & 0.019 \\
& $7 \leftarrow 0$ & 248.40 & 0.082 & & $38 \leftarrow 0$ & 222.87 & 0.006 \\
& $6 \leftarrow 0$ & 256.14 & 0.004 & & $37 \leftarrow 0$ & 224.07 & 0.002 \\
& $5 \leftarrow 0$ & 278.81 & 0.016 & & $35 \leftarrow 0$ & 226.53 & 0.007 \\
& $4 \leftarrow 0$ & 282.24 & 0.253 & & $34 \leftarrow 0$ & 228.83 & 0.003 \\
& $3 \leftarrow 0$ & 302.59 & 0.056 & & $32 \leftarrow 0$ & 231.28 & 0.156 \\
& $2 \leftarrow 0$ & 338.36 & 0.010 & & $31 \leftarrow 0$ & 235.43 & 0.028 \\
& $1 \leftarrow 0$ & 362.42 & 0.216 & & $30 \leftarrow 0$ & 239.91 & 0.001 \\
& & & & & $28 \leftarrow 0$ & 246.79 & 0.023 \\
& & & & & $25 \leftarrow 0$ & 258.05 & 0.002 \\
& & & & & $22 \leftarrow 0$ & 264.69 & 0.012 \\
& & & & & $21 \leftarrow 0$ & 270.84 & 0.001 \\
& & & & & $20 \leftarrow 0$ & 278.71 & 0.050 \\
& & & & & $19 \leftarrow 0$ & 281.97 & 0.127 \\
& & & & & $18 \leftarrow 0$ & 288.47 & 0.036 \\
& & & & & $17 \leftarrow 0$ & 294.67 & 0.011 \\
& & & & & $16 \leftarrow 0$ & 302.27 & 0.020 \\
& & & & & $15 \leftarrow 0$ & 306.32 & 0.005 \\
& & & & & $13 \leftarrow 0$ & 312.61 & 0.020 \\
& & & & & $9 \leftarrow 0$ & 355.83 & 0.004 \\
& & & & & $8 \leftarrow 0$ & 364.39 & 0.038 \\
& & & & & $7 \leftarrow 0$ & 374.59 & 0.044 \\
& & & & & $5 \leftarrow 0$ & 432.38 & 0.194 \\
& & & & & $4 \leftarrow 0$ & 470.85 & 0.016 \\
& & & & & $3 \leftarrow 0$ & 597.44 & 0.004 \\
& & & & & $2 \leftarrow 0$ & 739.89 & 0.040 \\
\hline
\end{longtable}
\endgroup
\vspace{26pt}

\begin{longtable}{cccccccc}
\caption{Electronic transition properties 
of neutral and cationic coronene (C$_{24}$H$_{12}$) 
and cyanocoronene (CNC, C$_{24}$H$_{11}$CN), 
including band assignments, 
excitation wavelengths (nm), 
and oscillator strengths.}\\
\label{tab:coronene} \\
\hline\hline
Species & Assignment & Position & Oscillator & Species & Assignment & Position & Oscillator \\
        &            & (nm)     & strength   &         &            & (nm)     & strength \\
\hline
\endfirsthead
\caption{continued.}\\
\hline\hline
Species & Assignment & Position & Oscillator & Species & Assignment & Position & Oscillator \\
        &            & (nm)     & strength   &         &            & (nm)     & strength \\
\hline
\endhead
\hline
\endfoot
Coronene & & & & Coronene cation & & & \\
(C$_{24}$H$_{12}$) & & & & (C$_{24}$H$_{12}^+$) & & & \\
& $47 \leftarrow 0$ & 199.29 & 0.003 & & $84 \leftarrow 0$ & 199.71 & 0.019 \\
& $40 \leftarrow 0$ & 203.73 & 0.033 & & $81 \leftarrow 0$ & 201.24 & 0.194 \\
& $39 \leftarrow 0$ & 203.73 & 0.033 & & $80 \leftarrow 0$ & 202.30 & 0.079 \\
& $38 \leftarrow 0$ & 208.27 & 0.291 & & $75 \leftarrow 0$ & 205.44 & 0.063 \\
& $37 \leftarrow 0$ & 208.27 & 0.291 & & $73 \leftarrow 0$ & 206.74 & 0.120 \\
& $32 \leftarrow 0$ & 212.57 & 0.003 & & $71 \leftarrow 0$ & 207.63 & 0.052 \\
& $31 \leftarrow 0$ & 212.57 & 0.003 & & $70 \leftarrow 0$ & 207.82 & 0.001 \\
& $27 \leftarrow 0$ & 217.29 & 0.011 & & $69 \leftarrow 0$ & 209.35 & 0.001 \\
& $4 \leftarrow 0$ & 302.81 & 0.690 & & $66 \leftarrow 0$ & 210.94 & 0.002 \\
& $3 \leftarrow 0$ & 302.81 & 0.690 & & $65 \leftarrow 0$ & 212.29 & 0.043 \\
& & & & & $62 \leftarrow 0$ & 215.20 & 0.004 \\
& & & & & $61 \leftarrow 0$ & 216.79 & 0.014 \\
& & & & & $60 \leftarrow 0$ & 217.53 & 0.026 \\
& & & & & $58 \leftarrow 0$ & 224.71 & 0.008 \\
& & & & & $54 \leftarrow 0$ & 227.73 & 0.006 \\
& & & & & $50 \leftarrow 0$ & 234.27 & 0.005 \\
& & & & & $47 \leftarrow 0$ & 245.32 & 0.005 \\
& & & & & $34 \leftarrow 0$ & 270.40 & 0.003 \\
& & & & & $32 \leftarrow 0$ & 274.37 & 0.036 \\
& & & & & $19 \leftarrow 0$ & 307.29 & 0.492 \\
& & & & & $18 \leftarrow 0$ & 309.26 & 0.587 \\
& & & & & $11 \leftarrow 0$ & 374.68 & 0.002 \\
& & & & & $9 \leftarrow 0$ & 388.44 & 0.054 \\
& & & & & $7 \leftarrow 0$ & 422.94 & 0.036 \\
& & & & & $6 \leftarrow 0$ & 463.65 & 0.019 \\
& & & & & $5 \leftarrow 0$ & 648.67 & 0.023 \\
& & & & & $4 \leftarrow 0$ & 669.62 & 0.064 \\
& & & & & $3 \leftarrow 0$ & 825.52 & 0.017 \\
& & & & & $2 \leftarrow 0$ & 847.78 & 0.013 \\
CNC & & & & CNC cation & & & \\
(C$_{24}$H$_{11}$CN) & & & & (C$_{24}$H$_{11}$CN$^+$) & & & \\
& $49 \leftarrow 0$ & 199.92 & 0.405 & & $98 \leftarrow 0$ & 199.60 & 0.022 \\
& $44 \leftarrow 0$ & 202.46 & 0.190 & & $96 \leftarrow 0$ & 200.02 & 0.013 \\
& $42 \leftarrow 0$ & 204.29 & 0.020 & & $93 \leftarrow 0$ & 200.90 & 0.063 \\
& $39 \leftarrow 0$ & 206.17 & 0.229 & & $92 \leftarrow 0$ & 201.62 & 0.002 \\
& $38 \leftarrow 0$ & 207.07 & 0.002 & & $89 \leftarrow 0$ & 203.45 & 0.041 \\
& $37 \leftarrow 0$ & 207.96 & 0.005 & & $87 \leftarrow 0$ & 204.29 & 0.080 \\
& $36 \leftarrow 0$ & 208.25 & 0.047 & & $86 \leftarrow 0$ & 205.46 & 0.010 \\
& $35 \leftarrow 0$ & 208.35 & 0.001 & & $85 \leftarrow 0$ & 205.70 & 0.438 \\
& $34 \leftarrow 0$ & 209.48 & 0.266 & & $82 \leftarrow 0$ & 207.91 & 0.037 \\
& $32 \leftarrow 0$ & 211.14 & 0.097 & & $80 \leftarrow 0$ & 208.92 & 0.009 \\
& $30 \leftarrow 0$ & 213.15 & 0.003 & & $79 \leftarrow 0$ & 209.54 & 0.027 \\
& $29 \leftarrow 0$ & 214.66 & 0.102 & & $78 \leftarrow 0$ & 210.70 & 0.014 \\
& $28 \leftarrow 0$ & 216.80 & 0.001 & & $77 \leftarrow 0$ & 211.04 & 0.027 \\
& $27 \leftarrow 0$ & 217.51 & 0.015 & & $75 \leftarrow 0$ & 212.69 & 0.015 \\
& $24 \leftarrow 0$ & 220.98 & 0.076 & & $74 \leftarrow 0$ & 213.52 & 0.027 \\
& $22 \leftarrow 0$ & 223.34 & 0.085 & & $72 \leftarrow 0$ & 214.78 & 0.010 \\
& $19 \leftarrow 0$ & 232.32 & 0.012 & & $71 \leftarrow 0$ & 216.00 & 0.023 \\
& $18 \leftarrow 0$ & 236.63 & 0.001 & & $70 \leftarrow 0$ & 217.12 & 0.003 \\
& $17 \leftarrow 0$ & 237.74 & 0.007 & & $69 \leftarrow 0$ & 218.24 & 0.047 \\
& $16 \leftarrow 0$ & 245.95 & 0.011 & & $67 \leftarrow 0$ & 218.95 & 0.066 \\
& $15 \leftarrow 0$ & 250.01 & 0.002 & & $66 \leftarrow 0$ & 220.81 & 0.002 \\
& $14 \leftarrow 0$ & 255.31 & 0.008 & & $64 \leftarrow 0$ & 221.81 & 0.010 \\
& $13 \leftarrow 0$ & 256.95 & 0.006 & & $63 \leftarrow 0$ & 223.83 & 0.024 \\
& $12 \leftarrow 0$ & 261.05 & 0.033 & & $61 \leftarrow 0$ & 225.70 & 0.001 \\
& $11 \leftarrow 0$ & 270.94 & 0.002 & & $60 \leftarrow 0$ & 228.97 & 0.009 \\
& $10 \leftarrow 0$ & 274.69 & 0.002 & & $59 \leftarrow 0$ & 231.99 & 0.002 \\
& $9 \leftarrow 0$ & 282.09 & 0.093 & & $57 \leftarrow 0$ & 234.72 & 0.005 \\
& $8 \leftarrow 0$ & 288.22 & 0.058 & & $56 \leftarrow 0$ & 235.41 & 0.004 \\
& $7 \leftarrow 0$ & 290.36 & 0.008 & & $55 \leftarrow 0$ & 237.81 & 0.006 \\
& $6 \leftarrow 0$ & 293.17 & 0.163 & & $54 \leftarrow 0$ & 238.44 & 0.002 \\
& $5 \leftarrow 0$ & 295.08 & 0.155 & & $53 \leftarrow 0$ & 240.75 & 0.002 \\
& $4 \leftarrow 0$ & 316.81 & 0.522 & & $52 \leftarrow 0$ & 241.80 & 0.002 \\
& $3 \leftarrow 0$ & 317.72 & 0.394 & & $49 \leftarrow 0$ & 246.78 & 0.003 \\
& $2 \leftarrow 0$ & 375.68 & 0.036 & & $48 \leftarrow 0$ & 251.38 & 0.012 \\
& $1 \leftarrow 0$ & 398.89 & 0.012 & & $47 \leftarrow 0$ & 252.98 & 0.002 \\
& & & & & $46 \leftarrow 0$ & 253.40 & 0.001 \\
& & & & & $45 \leftarrow 0$ & 256.45 & 0.002 \\
& & & & & $43 \leftarrow 0$ & 261.67 & 0.004 \\
& & & & & $41 \leftarrow 0$ & 266.75 & 0.003 \\
& & & & & $40 \leftarrow 0$ & 269.81 & 0.004 \\
& & & & & $38 \leftarrow 0$ & 270.60 & 0.005 \\
& & & & & $37 \leftarrow 0$ & 272.83 & 0.008 \\
& & & & & $36 \leftarrow 0$ & 274.44 & 0.006 \\
& & & & & $35 \leftarrow 0$ & 274.85 & 0.016 \\
& & & & & $33 \leftarrow 0$ & 280.74 & 0.014 \\
& & & & & $31 \leftarrow 0$ & 284.01 & 0.006 \\
& & & & & $30 \leftarrow 0$ & 285.99 & 0.002 \\
& & & & & $29 \leftarrow 0$ & 286.92 & 0.020 \\
& & & & & $28 \leftarrow 0$ & 288.25 & 0.003 \\
& & & & & $27 \leftarrow 0$ & 289.83 & 0.027 \\
& & & & & $26 \leftarrow 0$ & 291.58 & 0.009 \\
& & & & & $25 \leftarrow 0$ & 295.57 & 0.008 \\
& & & & & $24 \leftarrow 0$ & 297.63 & 0.040 \\
& & & & & $23 \leftarrow 0$ & 304.02 & 0.009 \\
& & & & & $22 \leftarrow 0$ & 309.44 & 0.059 \\
& & & & & $21 \leftarrow 0$ & 315.37 & 0.389 \\
& & & & & $20 \leftarrow 0$ & 320.88 & 0.351 \\
& & & & & $19 \leftarrow 0$ & 323.94 & 0.198 \\
& & & & & $17 \leftarrow 0$ & 334.10 & 0.001 \\
& & & & & $16 \leftarrow 0$ & 349.03 & 0.003 \\
& & & & & $10 \leftarrow 0$ & 396.10 & 0.065 \\
& & & & & $8 \leftarrow 0$ & 426.36 & 0.006 \\
& & & & & $7 \leftarrow 0$ & 432.72 & 0.028 \\
& & & & & $6 \leftarrow 0$ & 479.91 & 0.018 \\
& & & & & $5 \leftarrow 0$ & 645.12 & 0.027 \\
& & & & & $4 \leftarrow 0$ & 699.35 & 0.071 \\
& & & & & $3 \leftarrow 0$ & 844.16 & 0.022 \\
& & & & & $2 \leftarrow 0$ & 862.74 & 0.007 \\
\hline
\end{longtable}

\clearpage

\section{Benchmark calculations}
\label{app:benchmark}

\setlength{\tabcolsep}{1em}

\begin{table*}[ht!]
\centering
\caption{Comparison of computed
excitation wavelengths ($\lambda$ in nm) 
and oscillator strengths ($f$) with experimental
data for the benchmarked molecules. 
}
\label{tab:benchmark_detailed}
\begin{adjustbox}{max width=\textwidth}
\begin{tabular}{lccccccc}
\hline\hline
Species & Transition & Exp. $\lambda$ & Exp. $I_{\rm rel}$ & B3LYP $\lambda$ ($f$) & CAM-B3LYP $\lambda$ ($f$) & $\omega$B97X-D $\lambda$ ($f$) & EOM-CCSD $\lambda$ ($f$) \\
\hline
Benzene (C$_6$H$_6$)                  & S$_2$ (strong) & 184.2 & 1.000 & 178.2 (0.611) & 174.2 (0.627) & 174.0 (0.628) & 150.0 (1.118)$^a$ \\
                                      & S$_1$ (weak)   & 204.1 & 0.094 & 204.6 (0.001) & 224.2 (0.001) & 224.4 (0.001) & 203.1 (0.001) \\
Naphthalene (C$_{10}$H$_8$)           & S$_2$ (strong) & 211.6 & 1.000 & 212.0 (1.260) & 203.4 (1.325) & 202.9 (1.328) & 187.6 (1.507)$^a$ \\
                                      & S$_1$ (weak)   & 279.2 & 0.061 & 284.3 (0.061) & 262.7 (0.075) & 262.0 (0.077) & 279.2 (0.000) \\
Naphthalene cation (C$_{10}$H$_8^+$)  & A-type         & 674.1 & 1.000 & 579.3 (0.053) & 583.5 (0.066) & 594.1 (0.066) & 558.3 (0.001) \\
                                      & 3-0 (UV)       & 456.0 & 0.058 & 416.3 (0.006) & 379.6 (0.002) & 378.0 (0.003) & 496.7 (0.070) \\
                                      & 6-0 (UV)       & 376.9 & 0.231 & 345.4 (0.064) & 341.4 (0.073) & 334.9 (0.076) & 358.1 (0.067) \\
Pyrene (C$_{16}$H$_{10}$)             & S$_1$          & 232.3 & 1.000 & 231.8 (0.799) & 218.8 (1.033) & 217.5 (1.047) & 196.0 (1.028)$^a$ \\
                                      & S$_2$          & 265.2 & 0.426 & 271.3 (0.276) & 244.0 (0.417) & 242.7 (0.432) & 276.5 (0.345) \\
                                      & S$_3$          & 323.3 & 0.971 & 339.2 (0.276) & 307.1 (0.327) & 306.0 (0.333) & --- \\
Pyrene cation (C$_{16}$H$_{10}^+$)    & 6-0 (UV)       & 359.9 & 0.459 & 354.3 (0.032) & 327.7 (0.060) & 326.1 (0.057) & 360.8 (0.102) \\
                                      & 5-0 (A-type)   & 438.7 & 1.000 & 410.9 (0.253) & 412.0 (0.260) & 405.0 (0.271) & 416.0 (0.167) \\
                                      & 4-0 (weak)     & 483.3 & 0.063 & 456.0 (0.015) & 417.5 (0.013) & 417.0 (0.016) & 468.4 (0.051) \\
                                      & 2-0 (NIR)$^b$  & 781.6 & 0.099 & 694.6 (0.025) & 637.5 (0.036) & 647.8 (0.036) & --- \\
CNI cation (C$_9$H$_7$CN$^+$)         & 2-0 (A-type)   & 604.1 & 1.000 & 541.9 (0.076) & 505.6 (0.105) & 512.0 (0.106) & 480.7 (0.093) \\
\hline
\end{tabular}
\end{adjustbox}
\tablefoot{
The experimental intensities ($I_{\rm rel}$)
are normalized to the strongest band
in each spectrum.\\
\tablefoottext{a}{As the EOM-CCSD/cc-pVDZ results
for these transitions are significantly
blue-shifted due to basis set incompleteness,
they are excluded from the statistical
analysis (see text).}
\tablefoottext{b}{This transition is excluded from
the multi-method statistical analysis 
as the EOM-CCSD results are not available.
It is included here for reference only.}
}
\end{table*}

\begin{table*}[ht!]
\centering
\caption{Statistical errors of the excitation energies (eV) 
for each method relative to the experimental peak positions. 
}
\label{tab:benchmark_errors}
\begin{tabular}{lcccc}
\hline\hline
Method & No. of transitions & MAE (eV) & RMSE (eV)
& Max $|\Delta E|$ (eV)$^{b}$ \\
\hline
B3LYP/6-31+G(d)                 & 12    & 0.15 & 0.20 & 0.34 \\
CAM-B3LYP/6-311++G(d,p)         & 12    & 0.12 & 0.18 & 0.34 \\
$\omega$B97X-D/6-311++G(d,p)    & 12    & 0.11 & 0.18 & 0.36 \\
EOM-CCSD/cc-pVDZ                & 10$^a$ & 0.16 & 0.22 & 0.38 \\
\hline
\end{tabular}
\tablefoot{
The statistics are based on the 12 transitions marked 
in Table~\ref{tab:benchmark_detailed} 
(excluding those rows marked with $^a$ and $^b$).\\
\tablefoottext{a}{EOM-CCSD statistics 
    exclude benzene S$_2$, naphthalene S$_2$ (basis set deficiencies), and pyrene S$_3$, pyrene cation 2-0 (not available).}
\tablefoottext{b}{$\Delta E = E_{\rm calc} - E_{\rm exp}$.}
}
\end{table*}

\begin{table*}[ht!]
\centering
\caption{B3LYP/6-31+G(d) error breakdown by molecule and charge state.}
\label{tab:benchmark_breakdown}
\begin{tabular}{lccc}
\hline\hline
Species & No. of transitions & MAE (eV) & Max $|\Delta E|$ (eV) \\
\hline
Benzene (C$_6$H$_6$)                    & 2  & 0.02 & 0.03 \\
Naphthalene (C$_{10}$H$_8$)             & 2  & 0.06 & 0.08 \\
Naphthalene cation (C$_{10}$H$_8^+$)    & 3  & 0.20 & 0.34 \\
Pyrene (C$_{16}$H$_{10}$)               & 3  & 0.09 & 0.18 \\
Pyrene cation (C$_{16}$H$_{10}^+$)      & 2  & 0.05 & 0.06 \\
\hline
All neutrals                            & 7  & 0.06 & 0.18 \\
All cations                             & 5  & 0.14 & 0.34 \\
\hline
Overall                                 & 12 & 0.15 & 0.34 \\
\hline
\end{tabular}
\end{table*}


\begin{table*}[ht!]
\centering
\caption{Comparison of the relative band intensities 
(normalized to the strongest transition in each spectrum) 
for benzene, naphthalene, and pyrene.
} 
\label{tab:benchmark_os}
\begin{tabular}{lccccc}
\hline\hline
Species & Transition & Exp. $I_{\rm rel}$ & B3LYP $f_{\rm rel}$ & CAM-B3LYP $f_{\rm rel}$ & $\omega$B97X-D $f_{\rm rel}$ \\
\hline
Benzene (C$_6$H$_6$)         & S$_2$ & 1.000 & 1.000 & 1.000 & 1.000 \\
                             & S$_1$ & 0.094 & 0.002 & 0.002 & 0.002 \\
Naphthalene (C$_{10}$H$_8$)  & S$_2$ & 1.000 & 1.000 & 1.000 & 1.000 \\
                             & S$_1$ & 0.061 & 0.048 & 0.057 & 0.058 \\
Pyrene (C$_{16}$H$_{10}$)    & S$_1$ & 1.000 & 1.000 & 1.000 & 1.000 \\
                             & S$_2$ & 0.426 & 0.345 & 0.404 & 0.413 \\
                             & S$_3$ & 0.971 & 0.345 & 0.316 & 0.318 \\
\hline
\multicolumn{2}{c}{MAE (relative intensity)} & & 0.15 & 0.12 & 0.11 \\
\hline
\end{tabular}
\tablefoot{
Naphthalene cation, pyrene cation,
and CNI cation are omitted 
since their experimental (relative) intensities 
for multiple bands are not available.
}
\end{table*}

\end{appendix}


\begin{thebibliography}{30}
\expandafter\ifx\csname 
natexlab\endcsname\relax\def\natexlab#1{#1}\fi
\bibitem[Allamandola et al.(1985)]{Allamandola1985ApJ...290L..25A} Allamandola, L.~J., Tielens, A.~G.~G.~M., \& Barker, J.~R.\ 1985, \apjl, 290, L25.

\bibitem[Burkhardt et al.(2021)]{Burkhardt2021ApJ...913L..18B} Burkhardt, A.~M., Long Kelvin Lee, K., Bryan Changala, P., Shingledecker C.~N., Cooke I.~R., et al.\ 2021, \apjl, 913, 2, L18.

\bibitem[Cataldo et al.(2010)]{Cataldo2010AcSpA..77..998C} Cataldo, F., Iglesias-Groth, S., \& Manchado, A.\ 2010, Spectrochimica Acta Part A: Molecular Spectroscopy, 77, 5, 998.

\bibitem[Cernicharo et al.(2021)]{Cernicharo2021A&A...649L..15C} Cernicharo, J., Ag{\'u}ndez, M., Cabezas, C., Tercero B., Marcelino N., et al.\ 2021, \aap, 649, L15.

\bibitem[Cernicharo et al.(2024)]{Cernicharo_2024A&A...690L..13C} Cernicharo, J., Cabezas, C., Fuentetaja, R., Agundez M., Tercero B., et al.\ 2024, \aap, 690, L13.

\bibitem[Clayton et al.(2003)]{Clayton2003ApJ...592..947C} Clayton, G.~C., Gordon, K.~D., Salama, F., Allamandola, L.~J., Martin, P.~G., et al.\ 2003, \apj, 592, 2, 947.

\bibitem[Douglas-Walker et al.(2025)]{Douglas_Walker2025ESC.....9..134D} Douglas-Walker, T.~E., Ashworth, E.~K., Stockett, M.~H., Daly, F.~C., Chambrier, I., et al.\ 2025, ACS Earth and Space Chemistry, 9, 1, 134.

\bibitem[Falden et al.(2009)]{Falden2009} Falden, H.~H., Falster-Hansen, K.~R., Bak, K.~L., Rettrup, S., \& Sauer, S.~P.~A.\ 2009, J.~Phys.~Chem.~A, 113, 11995.

\bibitem[Frisch et al.(2016)]{Frisch2016} Frisch, M.~J., Trucks, G.~W., Schlegel, H.~B., Scuseria, G.~E., Robb, M.~A., et al\ 2016, Gaussian, Inc. 16, Revision C.01 (Wallingford CT: Gaussian, Inc.)

\bibitem[Halasinski et al.(2005)]{Halasinski2005ApJ...628..555H} Halasinski, T.~M., Salama, F., \& Allamandola, L.~J.\ 2005, \apj, 628, 1, 555.

\bibitem[Leger \& Puget(1984)]{Leger1984A&A...137L...5L} Leger, A. \& Puget, J.~L.\ 1984, \aap, 137, L5.

\bibitem[Li(2020)]{Li2020NatAs...4..339L} Li, A.\ 2020, Nature Astronomy, 4, 339.

\bibitem[Li et al.(2024a)]{Li2024MNRAS.529.4425L} Li, K., Li, A., Yang, X.~J. \& Fang, T.~T.\ 2024, \mnras, 529, 4, 4425.

\bibitem[Li et al.(2024b)]{Li2024ApJ...961..107L} Li, K., Li, A., Yang, X.~J. \& Fang, T.~T.\ 2024, \apj, 961, 1, 107.

\bibitem[McGuire et al.(2021)]{McGuire_2021Sci...371.1265M} McGuire, B.~A., Loomis, R.~A., Burkhardt, A.~M., Long Kelvin Lee, K., Shingledecker C.~N., et al.\ 2021, Science, 371, 6535, 1265.

\bibitem[Rajasekhar et al.(2022)]{Rajasekhar2022JQSRT.28308159R} Rajasekhar, B.~N., Dharmarpu, V., Das, A.~K., et al.\ 2022, \jqsrt, 283, 108159.

\bibitem[Gorai et al.(2026)]{Gorai2026}Gorai, K.K., Das, A.K., \& Shastri, A.\ 2026, {\it Journal of Physical Chemistry A} {\bf 130}, 4913.


\bibitem[Robin(1975)]{Robin1975}Robin, M.B.\ 1975, Higher Excited States of
              Polyatomic Molecules, Vol. II (London: Academic Press)

\bibitem[Runge \& Gross(1984)]{Runge1984PhRvL..52..997R} Runge, E. \& Gross, E.~K.~U.\ 1984, \prl, 52, 12, 997.

\bibitem[Salama et al.(1996)]{Salama1996ApJ...458..621S} Salama, F., Bakes, E.~L.~O., Allamandola, L.~J., Tielens, A.~G.~G.~M., et al.\ 1996, \apj, 458, 621.

\bibitem[Sita et al.(2022)]{Sita_2022ApJ...938L..12S} Sita, M.~L., Changala, P.~B., Xue, C., et al.\ 2022, \apjl, 938, 2, L12.

\bibitem[Steglich et al.(2011)]{Steglich2011ApJ...742....2S} Steglich, M., Bouwman, J., Huisken, F., Henning, Th., \ 2011, \apj, 742, 1, 2.

\bibitem[Tielens(2008)]{Tielens2008ARA&A..46..289T} Tielens, A.~G.~G.~M.\ 2008, \araa, 46, 289.

\bibitem[Wenzel et al.(2024)]{Wenzel_2024Sci...386..810W} Wenzel, G., Cooke, I.~R., Changala, P.~B., et al.\ 2024, Science, 386, 6723, 810.

\bibitem[Wenzel et al.(2025a)]{Wenzel2025NatAs...9..262W} Wenzel, G., Speak, T.~H., Changala, P.~B., Bergin, E.~A., Zhang, S., et al.\ 2025a, Nature Astronomy, 9, 262.

\bibitem[Wenzel et al.(2025b)]{Wenzel2025ApJ...984L..36W} Wenzel, G., Gong, S., Xue, C., Changala, P.~B., Holdren, M.~S., et al.\ 2025b, \apjl, 984, 1, L36.

\end{thebibliography}
\end{document}